\documentclass[11pt]{article}
\usepackage[margin=2.5cm]{geometry}
\usepackage{amsmath,amssymb,bm}
\usepackage{graphicx}
\usepackage{xcolor}
\usepackage{booktabs}
\usepackage{pdfpages}
\usepackage[hidelinks]{hyperref}
\usepackage{placeins}
\makeatletter
\newcommand{\authormark}[1]{\textsuperscript{#1}}
\newcommand{\address}[1]{\gdef\@address{#1}}
\newcommand{\email}[1]{\gdef\@email{#1}}
\renewcommand{\maketitle}{\begin{center}{\Large\bfseries\@title\par}\vspace{10pt}{\large\@author\par}\vspace{6pt}{\small\@address\par}\vspace{4pt}{\small\@email\par}\end{center}\vspace{6pt}}
\makeatother
\newenvironment{backmatter}{}{}
\newcommand{\bmsection}[1]{\subsection*{#1}}
\newcommand{\neff}{n_{\rm eff}}

\begin{document}
	
	\title{Large 18-GHz vacuum optomechanical coupling and radial Friedrich--Wintgen bound states in the continuum in GaAs/air Bragg membrane micropillars}

	\author{Qifeng Yao\authormark{1,*}, Guanghui Ren\authormark{2,3}, Xiaowen Li\authormark{4}, Qirong Xiao\authormark{4}, and Jun Zhang\authormark{5}}
	
	\address{\authormark{1}Division of Quantum State of Matter, Beijing Academy of Quantum Information Sciences, \\
		Beijing 100193, China\\
	    	\authormark{2}Integrated Photonics and Applications Centre (InPAC),\\
		 School of Engineering, RMIT University, Melbourne, VIC 3001, Australia\\
	       \authormark{3}ARC Centre of Excellence in Optical Microcombs for Breakthrough Science (COMBS)\\
	       \authormark{4}Department of Precision Instrument, Tsinghua University, Beijing 100084, China\\
           \authormark{5}State Key Laboratory of Semiconductor Physics and Chip Technologies, Institute of Semiconductors, \\
       Chinese Academy of Sciences, Beijing 100083, China}

	\email{\authormark{*}yaoqf@baqis.ac.cn}
	
	\maketitle
\begin{abstract}
		The optomechanical coupling of a vertical Bragg cavity is set by index confinement rather than by the spacer thickness: we derive closed-form expressions showing that the moving-boundary and photoelastic contributions scale as $\Delta n^2$ and $\Delta n$, limiting GaAs/AlAs micropillars to $g_0/2\pi\approx0.37$\,MHz at 18\,GHz. Replacing AlAs by air raises the coupling twelvefold to 4.4\,MHz but makes the quality factor $Q$ oscillate by two orders of magnitude with the radius $R$. We show that each maximum is a radial Friedrich--Wintgen quasi-bound state in the continuum, at which the TM$_0$ wave converted at the sidewall cancels its own direct emission. Projecting the outgoing field onto the low-$Q$ partner resonance shows that the partial $Q$ of this channel diverges as $|R-R_0|^{-n}$ with $n\simeq2$ as for a true BIC. This understanding enables designs reaching $Q\sim10^5$ in the resolved-sideband regime with $\Omega_m/\kappa\approx6.5$.
	\end{abstract}
	
	\section{Introduction}
	Cavity optomechanics at gigahertz frequencies combines a large phonon energy with coherent optical control \cite{Aspelmeyer2014,Chan2011,Riedinger2016}, and GaAs/AlAs Bragg micropillars are a natural platform for it, because the nearly equal acoustic and optical impedance contrasts of the two materials confine near-infrared photons and longitudinal phonons of the same wavelength in a single spacer layer \cite{Fainstein2013,Anguiano2017,Lamberti2017}. The optomechanical coupling of such a vertical cavity is commonly estimated as $\omega_c/d_c$, the optical frequency divided by the spacer thickness, but this estimate ignores two facts: the optical mode penetrates into the mirrors over a length inversely proportional to the index contrast $\Delta n$, and both the strain and the field change sign from one high-index layer to the next, whereby the mirror layers partly cancel the contribution of the spacer. A closed-form perturbation calculation (Section~\ref{sec:index}) shows that the moving-boundary and photoelastic couplings scale as $\Delta n^2$ and $\Delta n$, respectively, and a GaAs/AlAs stack with $\Delta n=0.61$ retains only 7\% and 39\% of $\omega_c/d_c$; the coupling of a vertical Bragg cavity is therefore set by index confinement and not by the spacer thickness.
	
	This observation suggests a membrane version of the Bragg pillar, in which the AlAs layers are replaced by air and the GaAs disks are held by narrow bridges; the index contrast then rises from 0.61 to 2.6 and the stack becomes a high-contrast one-dimensional photonic crystal, in which the vacuum coupling of an 18-GHz breathing mode increases twelvefold to $g_0/2\pi=4.4$\,MHz at $R=1\,\mu$m. The price is that the optical quality factor of the pillar becomes a strongly oscillating function of the radius $R$, which changes by two orders of magnitude between neighbouring maxima and minima and by more than an order of magnitude within a few tens of nanometres around each maximum.
	
	Oscillations of $Q$ with the diameter are known in conventional micropillars, where full numerical simulations reproduce them and attribute them to the coupling of the fundamental mode with higher-order guided modes and with the Bloch modes of the mirrors \cite{Lalanne2004,Reitzenstein2009,Gregersen2010}, but the partner resonance in such structures is not identified as a single radiation channel, and the position, height and width of the maxima depend on many structural parameters and are difficult to control. Related high-$Q$ states of single dielectric cylinders have been interpreted as quasi-BICs that arise from the interference of two leaky modes \cite{Rybin2017,Hsu2016,Koshelev2018}, among them a Si micropillar between Bragg mirrors in which the aspect ratio tunes the avoided crossing of two $m=0$ Mie-type modes of the pillar \cite{Kolodny2019} and dielectric rings in which the crossing of the two branches has been followed in the weak-coupling regime \cite{Solodovchenko2021}. BICs have also been used in cavity optomechanics, both to reduce the radiative loss of photons in small vertical microcavities whose movable mirror is a suspended photonic-crystal membrane \cite{Fitzgerald2021,Peralle2024,Manjeshwar2023} and to trap gigahertz phonons in phononic and optomechanical crystals or reduce the clamping loss of mechanical resonators \cite{Chen2016,Zhao2019,Tong2020,Liu2022,Yu2022,Tong2024}. In addition, acousto-optic modulation of a photonic BIC has been demonstrated in lithium niobate \cite{Yu2020}, and optical quasi-BICs of single high-index disks and of chains of silicon nanorods have been predicted to couple to mechanical modes near 10\,GHz with $g_0/2\pi$ between 0.8 and 2\,MHz \cite{Mercade2020,Yang2021}. In all of these works the BIC is engineered in periodic, planar or free-standing sub-wavelength structures. To our knowledge, a BIC in the optical mode of a three-dimensional vertical Bragg cavity, where photons and phonons share the same spacer, has not been considered.
	
	Here we identify the radiation channel of the membrane pillar and predict its maxima of $Q$, each of which turns out to be a radial Friedrich--Wintgen quasi-BIC selected by the radius alone. Rotational and mirror symmetry allow the sidewall to convert the HE$_{11}$-like cavity mode only into the TM$_0$ wave of the spacer, whose radial standing wave inside the disk forms a low-$Q$ partner resonance; at the radii that satisfy the Friedrich--Wintgen condition, the wave leaking out of this resonance cancels the wave radiated directly from the sidewall. This partner resonance follows from the slab dispersion and the facet reflection alone, without reference to the cavity mode, and therefore provides independent parameters to test the BIC model. Resolving the radiation by channel then shows that the partial quality factor of the TM$_0$ channel diverges as $|R-R_0|^{-n}$ with $n\simeq2$, as for a true BIC, while the total $Q$ is capped by oblique emission from the edges of the first mirror disks, and reducing the radius of these disks suppresses this emission and brings the breathing mode into the resolved-sideband regime. Unlike the Si micropillar of Ref.~\cite{Kolodny2019}, in which two Mie-type modes of the pillar anticross, the membrane pillar couples a cavity mode that keeps the HE$_{11}$ character of a Bragg-cavity mode weakly to the radial resonance of a single guided channel of the spacer, while the confinement of photons and phonons in the same spacer gives a vacuum coupling of several megahertz at 18\,GHz. The membrane pillar thus provides a transparent and largely analytic example of a three-dimensional BIC selected by a single geometric parameter as well as a design principle that can be transferred to other vertical Bragg resonators.

	\section{Index confinement sets the coupling of a Bragg cavity}\label{sec:index}
	For a planar $\lambda/2$ cavity with quarter-wave mirrors, in which the optical field and the longitudinal acoustic mode are co-resonant, first-order perturbation theory \cite{Johnson2002} with the transfer-matrix profiles gives the frequency shift per unit displacement of the spacer interfaces in closed form (SM, Section S1),
	\begin{gather}
		g_{\rm om}^{\rm geo}=-\frac{2\Delta n^2}{\Delta n^2+n_1n_2}\,\frac{\omega_c}{d_c},\notag\\
		g_{\rm om}^{\rm pe}=\frac{2}{3}\,\frac{n_2\,\Delta n\,p_{12}}{1+(Z_1/Z_2)(n_1/n_2)^2}\,\frac{\omega_c}{d_c},
		\label{eq:g1d}
	\end{gather}
	where $n_2$ and $n_1$ are the indices of the spacer material and of the low-index layer, $\Delta n=n_2-n_1$, $p_{12}$ is the photoelastic coefficient of the spacer material and $Z_i$ are the acoustic impedances. Both expressions fall far below the naive estimate $\omega_c/d_c$ because of two factors: the optical mode extends into the mirrors over a length inversely proportional to $\Delta n$, which dilutes the perturbation of the spacer, and both the strain and the field change sign from one high-index layer to the next, resulting in a partial cancellation of the spacer contribution by the mirror layers. For GaAs/AlAs at 907\,nm ($\Delta n=0.61$, $p_{12}=-0.42$ \cite{Adachi1983}) Eq.~\eqref{eq:g1d} gives $1.1$ and $6.4\times10^{12}$\,rad\,s$^{-1}$/nm, against $\omega_c/d_c=16.4\times10^{12}$\,rad\,s$^{-1}$/nm, in agreement with a numerical integration of the transfer-matrix profiles, and in three-dimensional GaAs/AlAs micropillars the vacuum coupling of the confined 18-GHz breathing mode is accordingly only $g_0/2\pi\approx0.3$--0.37\,MHz (SM, Table S1). In a GaAs/air stack the air gaps carry no strain and only the spacer moves, and the same calculation gives $|g_{\rm om}^{\rm geo}|=1.33\,\omega_c/d_c$ and $|g_{\rm om}^{\rm pe}|=1.69\,\omega_c/d_c$, about 20 and 4 times the GaAs/AlAs values relative to $\omega_c/d_c$. The three-dimensional calculation of Section~\ref{sec:struct} confirms that this gain survives in the pillar, where $g_0$ increases twelvefold. The membrane therefore provides the index confinement that the coupling requires.
	
	\section{Structure, modes and the radius dependence of $Q$}\label{sec:struct}
\begin{figure}[tbp]
		\centering
		\includegraphics[width=\linewidth]{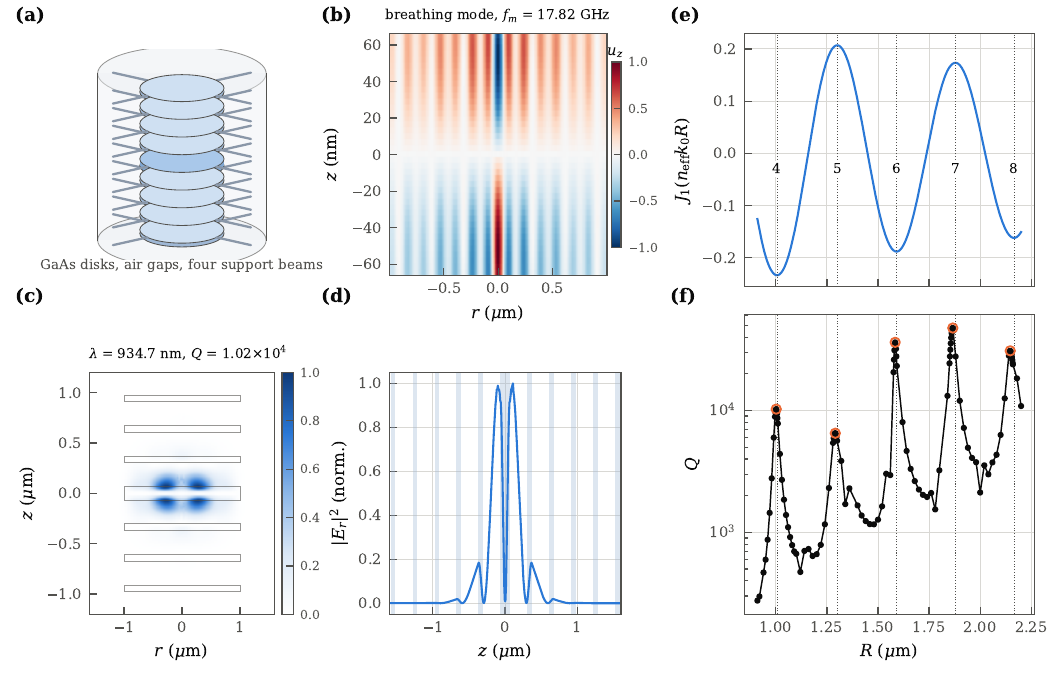}
		\caption{GaAs/air Bragg membrane micropillar. (a) Sketch of the GaAs disks held by four bridges (omitted in the simulations). (b) Vertical displacement of the spacer breathing mode at $R=1\,\mu$m. (c) $|\mathbf E|^2$ of the HE$_{11}$-like Bragg mode at $R=1\,\mu$m, with the GaAs disks outlined. (d) $|E_r|^2$ on the axis, with the GaAs layers shaded. (e) $J_1(\neff k_0R)$ with the TM$_0$ index of the spacer and $k_0$ evaluated at the cavity frequency $f(R)$; dotted lines mark the radial resonances $R_l$ of Eq.~\eqref{eq:Rl}. (f) Quality factor of the HE$_{11}$-like mode versus pillar radius; circles mark the maxima $l=4$--8.}
		\label{fig:membrane}
	\end{figure}

	The pillar [Fig.~\ref{fig:membrane}(a)] consists of a GaAs spacer of thickness $t_c=131.64$\,nm, which is a half wavelength at $\lambda_0=2n_{\rm G}t_c=950$\,nm for the GaAs refractive index $n_{\rm G}=3.6083$, and of $N=5$ mirror periods on each side made of 65.82\,nm GaAs and 237.2\,nm air, both a quarter wavelength thick; the bridges that hold the disks are omitted, which makes the problem axisymmetric and allows us to solve it for each azimuthal order $m$ with the finite-element method (COMSOL Multiphysics), using perfectly matched layers at the boundaries of the simulation domain (SM, Section S2). The fundamental cavity mode, the HE$_{11}$-like Bragg mode with $m=1$, lies at 935\,nm for $R=1\,\mu$m and is strongly localized in the spacer [Fig.~\ref{fig:membrane}(c)], where the in-plane field follows the planar transfer-matrix solution, with a node on the mid-plane and maxima at the two GaAs/air interfaces [Fig.~\ref{fig:membrane}(d)]. The in-plane field is therefore odd under the mirror operation $\sigma_z:z\to-z$, whereas the longitudinal component $E_z$ is even. Because the vertical breathing frequency of a thin disk scales inversely with its thickness and the GaAs/air interfaces reflect sound almost perfectly, the spacer supports a breathing mode at $f_m=17.8$\,GHz [Fig.~\ref{fig:membrane}(b)] that is not resonant in the thinner mirror disks. First-order perturbation theory including the moving-boundary and the photoelastic contributions \cite{Johnson2002,Baker2014}, with $p_{11}=-0.29$ and $p_{12}=-0.27$ at 950\,nm \cite{Adachi1983}, smaller in magnitude than at 907\,nm because the photoelastic dispersion is strong near the band edge, and $p_{44}=-0.072$ \cite{Baker2014}, gives a vacuum coupling of this mode to the optical mode of $g_0/2\pi=4.4$\,MHz at $R=1\,\mu$m, with moving-boundary and photoelastic parts $G/2\pi=-0.86$ and $-1.16$\,THz/nm and a zero-point amplitude $x_{\rm zpf}=2.2$\,fm. This is about twelve times the value $g_0/2\pi\approx0.37$\,MHz obtained from an axisymmetric calculation of GaAs/AlAs pillars of comparable radius that includes both contributions (SM, Section S1).
	
	While the resonance frequency of the cavity mode changes by only a fraction of a percent when the radius is varied, its quality factor oscillates over two orders of magnitude [Fig.~\ref{fig:membrane}(f)], with strongly asymmetric maxima at $R^*=1.002$, 1.291, 1.584, 1.866 and 2.147\,$\mu$m that are separated by an almost constant period of 0.28\,$\mu$m. The radial profile of $E_z$ on the mid-plane [Fig.~\ref{fig:radial}(b,c)] contains the key to the mechanism: inside the pillar it oscillates with a period of about 0.55\,$\mu$m that does not change with $R$, while outside it either decays (on a maximum) or carries an outgoing wave (away from it), and it is this lateral radiation that makes $Q$ differ so strongly between the maxima and the minima.

	\section{A single conversion channel and its radial resonance}\label{sec:channel}
	The spacer, a GaAs slab of normalized thickness $V=\tfrac12k_0t_c\sqrt{n_{\rm G}^2-1}=1.52$, guides only two waves, the $\sigma_z$-even TE$_0$ mode and the $\sigma_z$-odd TM$_0$ mode, which has $\neff=1.732$ at the cavity wavelength of 935\,nm. Since the cavity mode is $\sigma_z$-odd as well, mirror symmetry forbids it to leak into TE$_0$ and leaves TM$_0$ as the only guided lateral channel of the spacer. The conversion of the cavity mode into the TM$_0$ wave occurs at the sidewall, where the continuity of $D_r$ at $r=R$ requires a bound surface charge $\sigma_b=\varepsilon_0(n_{\rm G}^2-1)E_r(R^-,z)\cos\phi$, with $\phi$ the azimuthal angle. This charge forms a ring of vertical dipoles that launches the TM$_0$ wave, because the two have the same $z$-parity. The same coupling appears in exact form in the eigenvalue equation of a dielectric cylinder, whose TE and TM dispersion functions are coupled by an off-diagonal term proportional to $m\beta$ \cite{SnyderLove1983}, and the conversion is thus a direct consequence of the finite radius and of the angular momentum of the mode, and it disappears in the planar limit.
	
\begin{figure}[tbp]
		\centering
		\includegraphics[width=\linewidth]{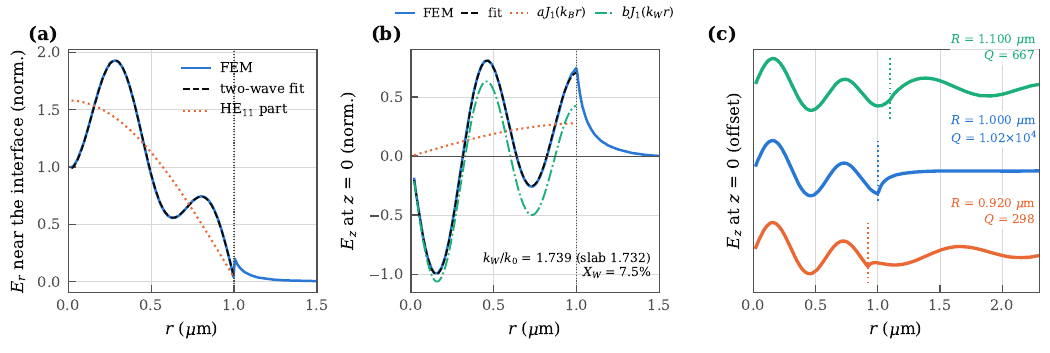}
		\caption{Radial structure of the cavity mode close to the $l=4$ maximum ($R=1.000\,\mu$m, 2\,nm below the maximum at $1.002\,\mu$m, $Q=1.02\times10^4$). (a) $E_r$ near the spacer interface (FEM), its fit by the HE$_{11}$ envelope plus the TM$_0$ term $J_1'(k_Wr)$, and the HE$_{11}$ part alone. (b) $E_z$ on the mid-plane, the two-wave fit of Eq.~\eqref{eq:mod} and its two components, the slow HE$_{11}$ part $aJ_1(k_Br)$, which vanishes on the axis, and the fast TM$_0$ part $bJ_1(k_Wr)$, which dominates $E_z$; $X_W$ is the TM$_0$ share of the spacer energy. (c) $E_z(r)$ on the mid-plane at $R=0.920$, 1.000 and 1.100\,$\mu$m, below, close to and above the maximum (vertically offset); dotted lines mark the sidewall.}
		\label{fig:radial}
	\end{figure}

	Inside the pillar the TM$_0$ wave is regular on the axis with $E_z\propto J_1(\neff k_0r)$. Its radial wavenumber is fixed by the slab dispersion at the cavity frequency, which makes the inner period $\lambda/\neff\simeq0.55\,\mu$m independent of $R$. A two-wave fit of the FEM profile at the $l=4$ maximum [Fig.~\ref{fig:radial}(b)] reproduces $E_z$ with an rms residual of 1.5\% and returns $k_W=1.739\,k_0$, within 0.4\% of the slab value. The same decomposition also accounts for the radial structure of $E_r$ near the spacer interface [Fig.~\ref{fig:radial}(a)], which deviates strongly from the smooth HE$_{11}$ envelope. The radius does not change this wavenumber but selects the values at which the standing wave has an antinode at the sidewall, $J_1'(\neff k_0R)=0$, that is
	\begin{equation}
		R_l=\frac{j'_{1,l}}{\neff k_0},\qquad R_{l+1}-R_l\simeq\frac{\lambda}{2\neff}.
		\label{eq:Rl}
	\end{equation}
	Evaluating $\neff$ at each maximum, from 1.731 at 935\,nm for $l=4$ to 1.691 at 946\,nm for $l=8$, gives $R_l=1.006$, 1.301, 1.592, 1.877 and 2.165\,$\mu$m and a period of 0.29\,$\mu$m. The FEM maxima lie 4, 10, 8, 11 and 18\,nm below these values [Fig.~\ref{fig:membrane}(e,f)], always on the side required by the Friedrich--Wintgen condition of Section~\ref{sec:bic} for a fixed sign of $\kappa(\gamma_B-\gamma_W)$. The mid-plane field is thus the superposition of the slow HE$_{11}$ envelope and this fast TM$_0$ wave,
	\begin{equation}
		\begin{aligned}
			E_z(r)&\simeq a\,J_1(k_Br)+b\,J_1(\neff k_0r)\\
			&\simeq a\,J_1(k_Br)\Big[1+M(r)\cos\big(\neff k_0r-\tfrac{3\pi}{4}+\varphi\big)\Big],\\
			M(r)&=\Big|\frac ba\Big|\frac{\sqrt{2/\pi\neff k_0r}}{|J_1(k_Br)|},
		\end{aligned}
		\label{eq:mod}
	\end{equation}
	with $\varphi=\arg(b/a)$ and $k_BR=1.72$ at the $l=4$ maximum. The modulation depth $M$ is of order unity even though the TM$_0$ wave carries only a few per cent of the spacer energy, because $E_z$ carries only about 2\% of the spacer energy of the Bragg mode but a several times larger fraction of that of the TM$_0$ wave. The modulation is therefore a sensitive measure of the TM$_0$ share of the spacer energy, $X_W=|b|^2u_W/W_{\rm sp}$, with $u_W$ from the slab profile and $W_{\rm sp}$ the spacer energy.
	
	The radial TM$_0$ resonance alone is very lossy: the TM$_0$ wave of the complete stack (the TM$_0$ supermode), whose evanescent tails extend into the mirror disks, is reflected at the sidewall with an amplitude $r$ of only 0.26--0.30 (SM, Section S4), so the disk acts as a low-finesse radial Fabry--P\'erot resonator whose round trips alone change the emitted power by at most $[(1+r)/(1-r)]^2\approx3$. The hundred-fold variation of $Q$ must instead come from interference between the field radiated directly by the sidewall source and the field that has made one or more radial round trips through the disk. Summing these round trips, with the phase $i\,e^{2i\neff k_0R}$ acquired by an inward wave that passes through the axis, gives the outgoing amplitude $A_{\rm out}=C[1+\xi F(R)]$, where $F=(1-ir\,e^{2i\neff k_0R})^{-1}$ describes the round trips and the complex number $\xi$ is the ratio of the resonant to the direct source amplitude (SM, Section S3), and adding the losses $1/Q_0$ of all non-interfering channels yields
	\begin{equation}
		\frac{1}{Q(R)}=\frac{1}{Q_0(R)}+\frac{1}{Q_d(R)}\,\Big|1+\xi F(R)\Big|^2 .
		\label{eq:Q}
	\end{equation}
	The second term of this Fano form vanishes only if $-1/\xi$ lies on the circle traced by $F(R)$ in the complex plane, a condition that a single real parameter cannot satisfy in general but that the coupled-mode analysis below shows to be met at one radius near each $R_l$ (SM, Section S3).
	
	\section{Friedrich--Wintgen quasi-BICs and their signatures}\label{sec:bic}
	To show quantitatively why the zero of Eq.~\eqref{eq:Q} is reached at one radius near each $R_l$, we describe the cavity mode and the radial TM$_0$ resonance as two coupled modes that share one radiation channel, using temporal coupled-mode theory \cite{Fan2003}. With $a_B$ and $a_W$ the amplitudes of the Bragg mode and of the radial resonance of order $l$, which radiate into this channel with rates $\gamma_B$ and $\gamma_W$, the effective Hamiltonian is
	\begin{gather}
		H_{\rm eff}=\begin{pmatrix}\omega_B&\kappa\\ \kappa&\omega_W(R)\end{pmatrix}-\frac{i}{2}\begin{pmatrix}\gamma_B&q\sqrt{\gamma_B\gamma_W}\\ q\sqrt{\gamma_B\gamma_W}&\gamma_W\end{pmatrix},\notag
		\\ \omega_W(R)\simeq\frac{c\,j'_{1,l}}{\neff R},
		\label{eq:Heff}
	\end{gather}
	where $\kappa$ is the near-field coupling produced by the sidewall charge $\sigma_b$ and $q=\pm1$ for a single common channel. One eigenvalue becomes real when the Friedrich--Wintgen condition \cite{Friedrich1985} is satisfied,
	\begin{equation}
		\omega_B-\omega_W(R^*)=\kappa\,\frac{\gamma_B-\gamma_W}{q\sqrt{\gamma_B\gamma_W}}.
		\label{eq:FW}
	\end{equation}
	Because time-reversal symmetry keeps all coupling constants real, the radius alone can satisfy this single real equation near each $R_l$, and at this Friedrich--Wintgen point the non-radiating state is a real superposition of the two modes with a TM$_0$ share $X_W=\gamma_B/(\gamma_B+\gamma_W)$. The condition has a transparent interpretation. Let $(C_B,C_W)$ be the eigenvector of $H_{\rm eff}$ that belongs to the cavity-like eigenvalue $\omega\simeq\omega_B$; its second row gives $C_W/C_B=(\kappa-iq\sqrt{\gamma_B\gamma_W}/2)/(\Delta+i\gamma_W/2)$ with $\Delta=\omega_B-\omega_W$. The outgoing TM$_0$ amplitude of this eigenmode is the sum of a direct path $\propto\sqrt{\gamma_B}$ and a resonant path $\propto q\sqrt{\gamma_W}\,C_W/C_B$. Because both paths end in the same channel, their imaginary parts cancel identically, and the sum vanishes when $\sqrt{\gamma_B}\,\Delta+q\sqrt{\gamma_W}\,\kappa=0$, which is Eq.~\eqref{eq:FW} for $\gamma_B\ll\gamma_W$. The cancellation requires the resonant enhancement and the $\pi$ phase change of the second path, which occur only near $R\simeq R_l$, but it takes place at a finite detuning $\Delta^*$, placing the maximum 10--40\,nm beyond the crossing. This is a Fano interference in parameter space rather than in frequency \cite{Limonov2017}, with the Friedrich--Wintgen condition marking the point where the Fano zero of the outgoing amplitude coincides with the eigenmode itself \cite{Bogdanov2019}. The asymmetric line shape of $Q(R)$ [Fig.~\ref{fig:membrane}(f)] and the zero of the outgoing amplitude discussed below are two manifestations of the same interference.
	
\begin{figure}[tbp]
		\centering
		\includegraphics[width=\linewidth]{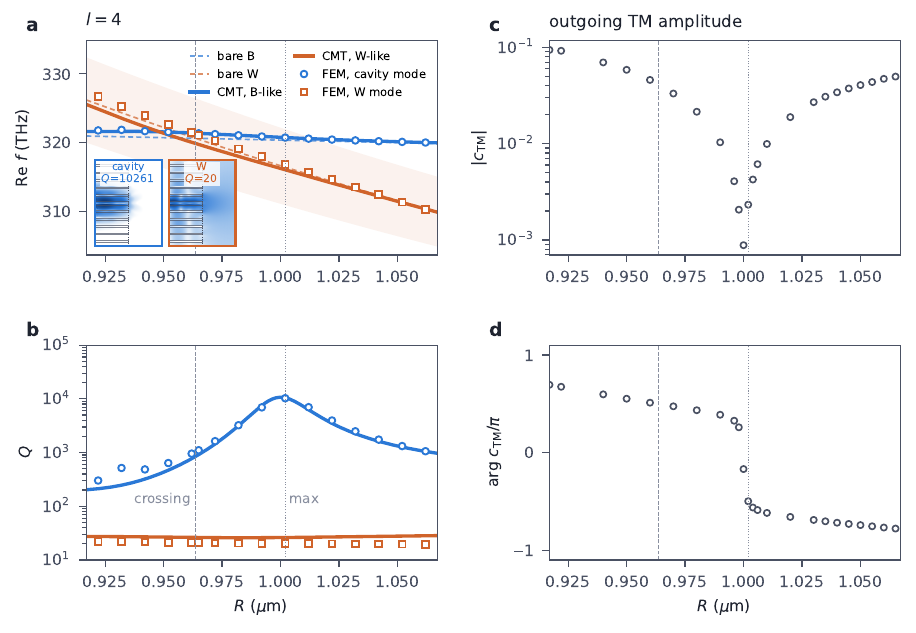}
		\caption{The quasi-BIC at the $l=4$ maximum. (a) Real frequency and (b) quality factor of the cavity mode (circles) and of the radial TM$_0$ resonance W (squares) from FEM, with the eigenvalues of the coupled-mode model of Eq.~\eqref{eq:Heff} (solid lines, parameters fitted to the cavity branch only) and the bare branches (dashed); the shaded band is $f_W\pm\gamma_W/2$, and dashed and dotted vertical lines mark the bare crossing and the maximum of $Q$. Insets: $\log_{10}|\mathbf E|^2$ (four decades) of the cavity mode and of the W mode at the maximum, on $0<r<R+1\,\mu$m and $|z|<1.75\,\mu$m. (c) Modulus and (d) phase of the outgoing TM amplitude $c_{\rm TM}$ of the cavity mode (FEM), sampled on the mid-plane 0.6\,$\mu$m outside the sidewall and referenced to the field inside the cavity. The same analysis for $l=7$ is shown in SM, Fig.~S3.}
		\label{fig:bic}
	\end{figure}

	The W branch can be constructed independently of the cavity mode. The resonance condition $r_s H^{(1)}_1(\beta R)=H^{(2)}_1(\beta R)$ for the TM$_0$ supermode, with $\beta(\omega)$ from the transfer matrix of the stack and the facet reflection $r_s$ from mode matching, gives $\omega_W(R)$ and $Q_W$ directly (SM, Section S4). The resulting $Q_W=29$, 34, 39, 44 and 49 for $l=4$--8 grow in proportion to $R$, as expected for a resonance that loses energy once per radial round trip, and the crossings $\omega_W=\omega_B$ lie 10--18\,nm below the FEM maxima, on the side required by Eq.~\eqref{eq:FW}. We take $\omega_W(R)$ and $\gamma_W$ from this calculation, allowing only a rigid shift in $R$ (SM, Section S4), and fit the eigenvalues of Eq.~\eqref{eq:Heff} to the FEM frequency $f(R)$ and quality factor $Q(R)$ of the cavity mode around each maximum, with a Bragg frequency $\omega_B$ linear in $R$, the coupling $\kappa$, the decay rate $\gamma_B$ and the non-interfering loss $\gamma_0$ as fit parameters. The loss $\gamma_0$ is added as $-i\gamma_0/2$ to the Bragg-mode element, which leaves Eq.~\eqref{eq:FW} as an approximate locator of the zero of the TM$_0$ amplitude but makes the eigenvector complex. The fit gives $|\kappa|/2\pi=1.28$, 0.71, 0.27, 0.23 and 0.17\,THz and $Q_B=\omega/\gamma_B=300$, 650, 1400, 2400 and 4400 for $l=4$--8, both decreasing approximately as $R^{-3}$. The fitted detuning $\Delta^*=3.8$\,THz at $l=4$ and 1.7\,THz at $l=7$ agrees with $f_B-f_W=3.9$ and 1.4\,THz at the FEM maxima. Because $|\kappa|<|\gamma_W-\gamma_B|/4$ everywhere (2.6\,THz at $l=4$, 1.8\,THz at $l=7$), the two modes are in the weak-coupling regime, as in dielectric rings \cite{Solodovchenko2021}: their real frequencies cross with a minimum separation below 10\,GHz, while their decay rates bifurcate, the W-like mode keeping $Q\approx30$--50 and the Bragg-like mode becoming nearly dark. The W mode obtained directly from FEM without any fit (SM, Section S4) confirms this picture [Fig.~\ref{fig:bic}(a,b); SM, Fig.~S3 for $l=7$]: its real frequency stays within 0.3--1\,THz of the computed branch, with $Q_W=20$ and 38, and crosses that of the cavity mode without repulsion at $R=0.963\,\mu$m for $l=4$ and $1.841\,\mu$m for $l=7$, 39 and 25\,nm before the cavity $Q$ reaches its maximum, while its field fills the spacer and radiates strongly into the mid-plane, where the cavity mode at the same radius is dark.
	
	The eigenvector of the fit can be checked against the FEM field of the cavity mode. At the $l=4$ maximum the two-wave decomposition of Eq.~\eqref{eq:mod} gives $b/a$ with a phase close to $\pi$ ($-0.99\pi$), as expected for the non-radiating state at the Friedrich--Wintgen point, and a TM$_0$ share $X_W=7.5\%$ of the spacer energy, corresponding to $|C_W/C_B|=\sqrt{X_W/(1-X_W)}\approx0.28$. At the following maxima $X_W=4.4$, 2.5, 2.0 and 1.4\%, again with real coefficients, and at $l=4$--7 the fitted radial wavenumber agrees with that of the TM$_0$ supermode of the full stack to within 0.15\% (SM, Section S4). The fitted eigenvectors carry TM$_0$ shares of 8.5, 4.9, 2.6, 1.8 and 1.1\% at $l=4$--8, in good agreement with these values obtained from the FEM fields. The coupled-mode description therefore accounts for the position, height and internal composition of every maximum with parameters that are either computed independently of the cavity mode or fitted to its eigenvalues alone.
	
	The quasi-BIC character is directly visible in the outgoing field [Fig.~\ref{fig:bic}(c,d)]. The amplitude $c_{\rm TM}$ of $E_z$ on the mid-plane outside the pillar falls to $9\times10^{-4}$ at the $Q$ maximum, one to two orders of magnitude below its values on either side, and its phase changes by about $-0.9\pi$ within 6\,nm of the maximum, as expected for a zero of a single complex amplitude approached along a one-parameter path. The power leaving through the spacer band, $|z|<0.12\,\mu$m, drops from 13.7\% of the total loss at $R=0.92\,\mu$m and 12.1\% at $R=1.10\,\mu$m to 1.0\% at the maximum, a reduction by factors of about 470 and 180 per stored energy. The near-field intensity differs little between these radii, and at the maximum the residual loss leaves through the sidewalls of the first two mirror disks at $0.5\lesssim|z|\lesssim1\,\mu$m (SM, Fig.~S6).
	
\begin{figure}[tbp]
		\centering
		\includegraphics[width=\linewidth]{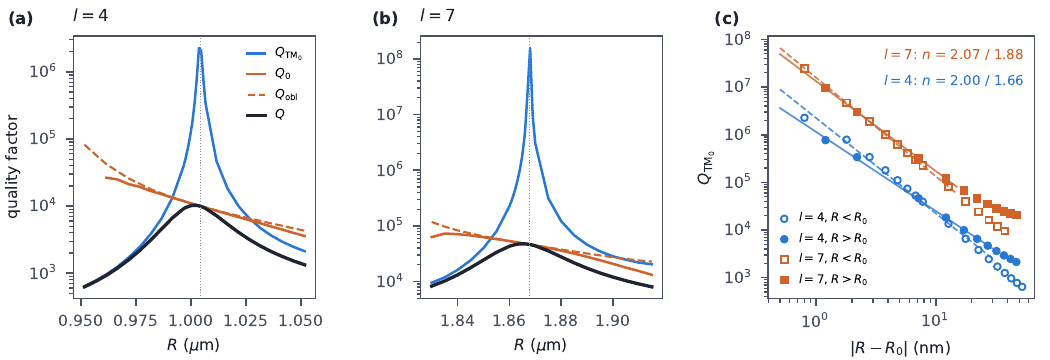}
		\caption{The TM$_0$ channel as a bound state in the continuum. (a,b) Partial quality factors through the maxima $l=4$ and $l=7$ from the projection of the outgoing field onto the field of the W mode: TM$_0$ channel ($Q_{\rm TM_0}$), the remaining channels ($Q_0$), the oblique channel from a two-template decomposition ($Q_{\rm obl}$, dashed) and the total $Q$; dotted lines mark the zero $R_0$ of the TM$_0$ amplitude. (c) $Q_{\rm TM_0}$ versus $|R-R_0|$ on both sides of $R_0$ (open: $R<R_0$, filled: $R>R_0$), with power laws $Q_{\rm TM_0}\propto|R-R_0|^{-n}$ fitted separately on each side (dashed: $R<R_0$, the side of the crossing; solid: $R>R_0$); the exponents are given in the same order.}
		\label{fig:div}
	\end{figure}

	Projecting the complex outgoing field on a closed surface onto the outgoing field of the W mode at the same radius, which radiates almost exclusively into the TM$_0$ channel, makes the channel separation quantitative (SM, Section S6). At the maxima this channel carries only about 3\% of the loss, $Q_{\rm TM_0}\approx3\times10^5$ at $l=4$ and $2\times10^6$ at $l=7$, two to three hundred times less than far from the maxima. The remaining loss, $Q_0\approx1.06\times10^4$ and $4.9\times10^4$, agrees with $\gamma_0$ of the coupled-mode fit to within 8\% [Fig.~\ref{fig:div}(a,b)], providing an independent check on the outgoing field and showing that the peak height is set almost entirely by the oblique channel rather than by a weakening of the interference. As BIC theory predicts, the radiative quality factor of the channel that closes diverges approximately as $|R-R_0|^{-2}$ \cite{Koshelev2018}. Resolved by channel, $Q_{\rm TM_0}$ follows this law, rising by about three orders of magnitude as $|R-R_0|$ decreases from 50 to 1\,nm on both sides of a radius $R_0$ close to the $Q$ maximum [Fig.~\ref{fig:div}(c)], with fitted exponents of 2.00 and 2.07 on the crossing side, where the W mode is the most faithful template of the TM$_0$ channel, and 1.66 and 1.88 on the other side. The partial quality factor reaches $2\times10^6$ and $1.6\times10^8$ at the grid points closest to $R_0$ without saturation, whereas the total $Q$ saturates at $Q_0$ because the oblique channel does not participate in the interference. For the remaining maxima $l=5$, 6 and 8, the total quality factor follows the same scaling once the non-interfering loss is subtracted, $1/Q\simeq1/Q_0+\alpha(R-R^*)^2$, with fitted exponents of 1.74, 2.08 and 2.03. The angular distribution is consistent with this picture: the fraction emitted close to the mid-plane, which away from the maxima follows the $\sin^2\theta$ pattern of the vertical-dipole ring formed by $\sigma_b$, collapses at the maxima (SM, Section S6).
	
	\section{Residual loss and optomechanical figures of merit}\label{sec:fom}
	Equation~\eqref{eq:Q} implies that the peak height is set by the non-interfering losses. The sequence of maxima (SM, Table S3) gives peak quality factors between $6.5\times10^3$ and $4.8\times10^4$ for $l=4$--8, never approaching the value $1.5\times10^6$ of the planar cavity with the same mirrors even at the largest radii. The emission pattern at the $l=7$ maximum (SM, Fig.~S5) identifies the residual channel: only 2\% of the power leaves within 5$^\circ$ of the mid-plane, where the TM$_0$ channel is suppressed, and less than 1\% crosses the sidewall within the spacer height, whereas 92\% is emitted at polar angles between 40$^\circ$ and 85$^\circ$ from the sidewalls of the first one or two mirror disks, where the cavity field is still strong. At $l=6$ the TM$_0$ channel is less completely closed and part of the loss is emitted closer to the axis, which keeps its maximum below that at $l=7$. This oblique scattering does not decrease with radius once $R\gtrsim1.6\,\mu$m, because it is set by the field at the edges of the mirror disks adjacent to the spacer.
	
	The breathing frequency changes by less than 1\% along the sequence (17.8--17.9\,GHz), whereas $g_0$ decreases as $1/R$ from 4.4\,MHz at $l=4$ to 2.2\,MHz at $l=8$, because the zero-point motion scales with the inverse square root of the disk mass while the coupling per unit displacement is nearly independent of $R$. The optical linewidth $\kappa/2\pi=f/Q$ drops from 31\,GHz at $l=4$ to 6.7\,GHz at $l=7$, so that $\Omega_m/\kappa$ crosses unity between $l=5$ and $l=6$ and reaches 2.7 at $l=7$ (SM, Table S3), placing the device in the resolved-sideband regime required for ground-state cooling and state transfer. At the same maximum $g_0/\kappa=3.8\times10^{-4}$, which for a mechanical quality factor of $10^4$ gives a single-photon cooperativity of order $10^{-3}$. The optimum within the present design is therefore the $l=6$ or $l=7$ maximum, $R\simeq1.6$--$1.9\,\mu$m, beyond which $Q$ no longer increases while $g_0$ keeps decreasing; a further increase of $Q$ requires suppressing the field at the edges of the first mirror disks, which we address in Section~\ref{sec:disc}.
	
	\section{Discussion}\label{sec:disc}
	The membrane pillar provides a transparent example of a Friedrich--Wintgen quasi-BIC in a three-dimensional resonator, because its symmetries reduce the problem to a single guided channel, into which the cavity mode is converted as TM$_0$ while conversion into TE$_0$ is forbidden. Since the thin spacer guides no other $\sigma_z$-odd wave, one geometrical parameter is enough to close this channel, as predicted by Eq.~\eqref{eq:FW}. Because the non-interfering loss makes the eigenvector complex, an exact zero of the TM$_0$ amplitude requires two real conditions and is expected only at isolated points of a two-parameter plane, where $Q$ would still be bounded by $Q_0$. The spacer thickness is not a suitable second parameter, since like the radius it changes essentially only the detuning of Eq.~\eqref{eq:FW}, although it raises the $Q$ maximum by about 15\% per nanometre through a reduction of the oblique loss (SM, Section S7). Because a one-parameter scan such as that of Fig.~\ref{fig:bic}(c,d) only passes close to such a point, the phase of $c_{\rm TM}$ changes by nearly but not exactly $\pi$. In this sense the states discussed here are quasi-BICs of a finite resonator, in which one radiation channel is closed and the others are not. The oscillations of $Q$ in conventional GaAs/AlAs micropillars \cite{Lalanne2004,Reitzenstein2009,Gregersen2010} are the low-contrast counterpart of the same physics, in which several weak channels act simultaneously and the maxima are correspondingly broader.
	
	The results combine into design rules that can be transferred to other material pairs and wavelengths. Once the high-index material and the operating wavelength are chosen, the half-wave spacer and the quarter-wave mirror layers are fixed, and so is the breathing frequency of the free spacer, $f_m\simeq v/2t_c=n_2v/\lambda$, which does not depend on the radius and gives about 18\,GHz for GaAs at 950\,nm. Higher mechanical frequencies therefore require a shorter wavelength or a material with a larger product $n_2v$ rather than a different lateral design. The coupling per unit displacement is then set by the index confinement through Eq.~\eqref{eq:g1d}, which favours the largest available contrast. Since the effective mass of the spacer mode grows as $R^2$ while $G$ hardly depends on the radius, $g_0\propto1/R$, which the values of SM, Table S3, follow to within 9\% ($g_0R=4.4$--$4.8$\,MHz\,$\mu$m). A higher mechanical frequency reduces the coupling, because the zero-point amplitude $x_{\rm zpf}=(\hbar/2m_{\rm eff}\Omega_m)^{1/2}$ decreases with $\Omega_m$, but it is favoured by the resolved-sideband regime, and the two requirements are usually traded against each other: optomechanical crystals reach $g_0/2\pi\approx0.2$--1.1\,MHz at 2.5--9\,GHz \cite{Chan2011,Balram2014,SafaviNaeini2014}, whereas the index confinement of the membrane pillar provides $g_0/2\pi=4.4$\,MHz at 17.8\,GHz, i.e. a larger coupling at a two to seven times higher frequency, in a structure that can operate in the resolved-sideband regime once the first mirror disks are tapered, as shown below. Because $g_0$ decreases with $R$ while $Q$ increases along the sequence of maxima predicted by Eq.~\eqref{eq:Rl}, the best compromise is the smallest maximum that reaches the resolved-sideband regime, $l=6$ or 7 in the present structure.
	
	Beyond this point the figure of merit is limited by the oblique scattering at the first mirror disks, a channel that can be addressed directly. We reduce only the radius of the first mirror disk on each side of the spacer, keeping the pillar radius $R$ of all other disks and all layer thicknesses unchanged, and relocate the maximum of $Q$ by rescanning $R$ around it. A reduction by 75\,nm raises the $l=4$ maximum by a factor of 3.9 to $Q=4.1\times10^4$, and a reduction by 60\,nm raises the $l=7$ maximum by a factor of 2.4 to $Q=1.15\times10^5$ at frequencies that change by less than 0.1\,THz, whereas enlarging these disks or changing the GaAs fraction of the first period lowers $Q$. A parabolic interpolation of $1/Q$ between reductions of 50, 60 and 75\,nm places the optimum at about 65\,nm with $Q\approx1.25\times10^5$, so that a finer search would gain less than 10\%. As in the untapered pillar, the optimum of the tapered pillar lies a few nanometres inside the zero of $c_{\rm TM}$, because the oblique loss increases with radius across each maximum (SM, Section S6) and the $Q$ maximum is therefore a compromise between decreasing TM$_0$ loss and increasing oblique loss. The gain saturates beyond 60--75\,nm: at $l=7$ a reduction by 75\,nm already gives a slightly lower maximum of $1.08\times10^5$, and a reduction by 90\,nm brings another mode of the stack close to the cavity mode, which lowers the spacer fraction and reduces the maximum to $3.8\times10^4$, even below that of the untapered pillar. The optomechanical coupling is not affected, because the mechanical mode is confined to the unmodified spacer and the fraction of the optical energy in the spacer changes by less than 1\%. The tapered $l=7$ pillar therefore combines $g_0/2\pi\simeq2.5$\,MHz with $\kappa/2\pi=2.8$\,GHz, $\Omega_m/\kappa\approx6.5$ and $g_0/\kappa\approx9\times10^{-4}$, while the tapered $l=4$ pillar, with $g_0/2\pi=4.4$\,MHz and $\kappa/2\pi\approx8$\,GHz, reaches $\Omega_m/\kappa\approx2.2$. The ultimate bound for a given radius is set by the planar quality factor of the stack, $g_0/\kappa\le g_0Q_{\rm planar}/\omega_c\approx2\times10^{-2}$ at $R=1\,\mu$m. This bound cannot be approached as long as the TM$_0$ channel is only suppressed and not closed, but it shows that the coupling itself is no longer the limiting factor in this geometry.
	
	The results are based on axisymmetric simulations that omit the support bridges, which in a three-dimensional simulation of a pillar with $R=1\,\mu$m reduced the quality factor of the HE$_{11}$-like mode by about 40\%. The values of $Q$ given here should therefore be regarded as upper bounds for a given radius, although the positions of the maxima and the channel analysis are not affected. Fabrication disorder, surface absorption and the mechanical dissipation of the bridges will further reduce the figures of merit and remain to be assessed experimentally.
	
	\section{Conclusion}
	We have shown that the optomechanical coupling of a vertical Bragg cavity is set by index confinement rather than by the spacer thickness, with moving-boundary and photoelastic contributions that scale as $\Delta n^2$ and $\Delta n$; replacing the AlAs layers by air therefore raises the vacuum coupling of an 18-GHz micropillar twelvefold. The strong oscillation of the optical quality factor that the resulting GaAs/air membrane pillar shows as a function of the radius results from a single symmetry-selected conversion of the HE$_{11}$-like cavity mode into the TM$_0$ wave of the spacer at the sidewall, whose radial standing wave produces Friedrich--Wintgen quasi-bound states in the continuum at radii given in closed form. These states are identified by a zero and a phase jump of the outgoing TM amplitude, by the suppression of the power radiated through the spacer and by a divergence of the partial quality factor of the TM$_0$ channel as $|R-R_0|^{-2}$. The oblique scattering at the first mirror disks, which does not take part in the interference, then limits the quality factor to below $5\times10^4$, and reducing the radius of these disks by 60--75\,nm lifts this limit to $1.1\times10^5$, which places the 17.9-GHz breathing mode in the resolved-sideband regime with $\Omega_m/\kappa\approx6.5$ at $g_0/2\pi\simeq2.5$\,MHz for $R\simeq1.86\,\mu$m, and with $\Omega_m/\kappa\approx2.2$ at $g_0/2\pi=4.4$\,MHz for the smallest pillar.
	
	\FloatBarrier
\begin{backmatter}\sloppy
		\bmsection{Funding}
		This work was supported by the French-Chinese Foundation for Science and its Applications (FFCSA), by the
		National Natural Science Foundation of China (11904026, 12174027) and the Quantum Science
		and Technology National Science and Technology Major Project (2023ZD0300500). J. Z. acknowledges the funding support from the National Science Foundation of China (NSFC12525405).
		
		\bmsection{Disclosures}
		The authors declare no conflicts of interest.
		
		\bmsection{Data availability}
		Data underlying the results presented in this paper are not publicly available at this time but may be obtained from the authors upon reasonable request.
		
		\bmsection{Supplemental document}
		See Supplement material for supporting content.
	\end{backmatter}

\clearpage


\section*{Supplementary material}

# Large 18-GHz vacuum optomechanical coupling and radial Friedrich–Wintgen bound states in the continuum in GaAs/air Bragg membrane micropillars: supplemental document


Qifeng Yao[1,*], Guanghui Ren[2,3], Xiaowen Li[4], Qirong Xiao[4], and Jun Zhang[5]

[1]Division of Quantum State of Matter, Beijing Academy of Quantum Information Sciences, Beijing 100193, China
[2]Integrated Photonics and Applications Centre (InPAC), School of Engineering, RMIT Unveristy, Melbourne, VIC 3001, Australias
[3]ARC Centre of Excellence in Optical Microcombs for Breakthrough Science(COMBS)
[4]Departement of Precision Instrument, Tsinghua University, Beijing 100084, China
[5]State Key Laboratory of Semiconductor Physics and Chip Technologies, Institute of Semiconductors, Chinese Academy of Sciences, Beijing 100083, China
[*]yaoqf@baqis.ac.cn



**Abstract**

This document provides the reference GaAs/AlAs Bragg cavity and micropillar, the numerical methods, the closed-form quality factor and the Friedrich–Wintgen condition, the coupled-mode analysis of the maxima including the facet reflection of the $\mathrm{TM}_0$ supermode, the field patterns of the higher-order maxima, the channel decomposition of the radiated power, the scan of the spacer thickness and the optomechanical figures of merit at the maxima.


## S1 Reference: GaAs/AlAs Bragg cavity and micropillar

The planar GaAs/AlAs cavity [Fig. S1(a)] has a 126.4-nm GaAs spacer and mirrors of 63.2 nm GaAs and 76.1 nm AlAs ($n_2 = 3.59$, $n_1 = 2.98$). The transfer matrix places the optical mode at 907.4 nm and, with $\rho v = 5317\,\mathrm{kg\,m^{-3}} \times 4730\,\mathrm{m\,s^{-1}}$ for GaAs and $3760\,\mathrm{kg\,m^{-3}} \times 5650\,\mathrm{m\,s^{-1}}$ for AlAs, the longitudinal acoustic mode at 18.64 GHz, with nearly coincident profiles that are both maximal at the spacer/AlAs interfaces [Fig. S1(c)]. From one period to the next the fields are multiplied by the eigenvalue $-n_1/n_2$ of the one-period transfer matrix, whose modulus gives the attenuation and whose sign the $\pi$ phase jump, and inserting these profiles into the perturbation formula [1]

$$\Delta\omega = -\frac{\omega_c}{2} \frac{\int \Delta\varepsilon\, |\mathbf{E}|^2\, \mathrm{d}V}{\int \varepsilon\, |\mathbf{E}|^2\, \mathrm{d}V} \tag{S1}$$

gives, for co-resonant quarter-wave layers, the couplings of Eq. (1) of the main text per unit displacement of the spacer interfaces,

$$g_{\mathrm{om}}^{\mathrm{geo}} = -\frac{2\Delta n^2}{\Delta n^2 + n_1 n_2}\, \frac{\omega_c}{d_c}, \qquad g_{\mathrm{om}}^{\mathrm{pe}} = \frac{2}{3}\, \frac{n_2\, \Delta n\, p_{12}}{1 + (Z_1/Z_2)(n_1/n_2)^2}\, \frac{\omega_c}{d_c}, \tag{S2}$$

where $\Delta n = n_2 - n_1$, $Z_i = \rho_i v_i$ are the acoustic impedances and $\Delta\varepsilon = -\varepsilon^2 p_{12} S_{zz}$ for the in-plane field, with the photoelastic response of AlAs neglected. The normalization $\int \varepsilon |\mathbf{E}|^2 \mathrm{d}z = \lambda E_0^2 n_2^2/(4\Delta n)$ shows that the mode length grows as $1/\Delta n$, because the field penetrates into the mirrors over a length inversely proportional to the index contrast. The overlap of the strain $S \propto \cos(\pi z/d_c)$ with $|E|^2 \propto \sin^2(\pi z/d_c)$ in the spacer gives the factor 2/3, and the mirror layers, whose contributions alternate in sign with the ratio $-(Z_1/Z_2)(n_1/n_2)^2$ per period because strain and field change sign from one GaAs layer to the next, give the denominator. A numerical integration of the transfer-matrix profiles of Fig. S1 gives 1.09 and $6.38 \times 10^{12}\,\mathrm{rad\,s^{-1}/nm}$, against 1.10 and 6.37 from Eq. (S2) with $p_{12} = -0.42$ at 907 nm [2], with the same sign for both contributions. These values lie below $\omega_c/d_c = 16.4 \times 10^{12}\,\mathrm{rad\,s^{-1}/nm}$ by factors of 15 and 2.6 and scale as $\Delta n^2$ and $\Delta n$ for $\Delta n \ll n$, so a large coupling in a vertical cavity requires strong index confinement rather than only a thin spacer. For the membrane, in which only the spacer moves and the air gaps carry no strain ($Z_1 \to 0$), the same calculation gives $g_{\mathrm{om}}^{\mathrm{geo}} = -2(n_2^2 - 1)\Delta n\, \omega_c/(n_2^3 d_c)$ and $g_{\mathrm{om}}^{\mathrm{pe}} = \frac{2}{3} n_2 \Delta n\, p_{12}\, \omega_c/d_c$, i.e. $1.33\, \omega_c/d_c$ and $1.69\, \omega_c/d_c$ in magnitude for $\Delta n = 2.61$ and $p_{12} = -0.27$ at 950 nm [2], about 20 and 4 times the GaAs/AlAs values relative to $\omega_c/d_c$.

In three-dimensional pillars with 30 periods on each side, confined breathing modes near 18.7 GHz exist at radii where the radial order is quantized [3] and their parity alternates with the radial quantum number, between symmetric modes whose vertical displacement $u_z(r)$ peaks on the axis ($R = 0.98\,\mu\mathrm{m}$) and antisymmetric modes in which it peaks off the axis ($R = 1.40\,\mu\mathrm{m}$) [Fig. S2(c) and Table S1]. At $R = 0.98$ and $1.40\,\mu\mathrm{m}$ the cavity mode,

at 18.760 and 18.707 GHz, keeps 66% and 56% of its elastic energy within $\pm 0.6\,\mu$m of the spacer and 95% of the spacer energy in the vertical displacement, far more than any other mode in the band, although at $1.40\,\mu$m a less confined mode lies only 8 MHz below it. The vacuum coupling of both types stays near $2 \times 10^6\,\mathrm{rad\,s^{-1}}$, i.e. $g_0/2\pi \approx 0.3$–$0.37$ MHz (Table S1, where the coupling factors and $g_0$ are angular quantities). Because the photoelastic constants of GaAs are strongly dispersive below the band gap, different values are used near 907 nm for the GaAs/AlAs pillar and near 935–950 nm for the membrane pillar ($p_{11} = -0.29$, $p_{12} = -0.27$, Section S2), and since the membrane values are the smaller ones the comparison of $g_0$ in the main text is conservative.

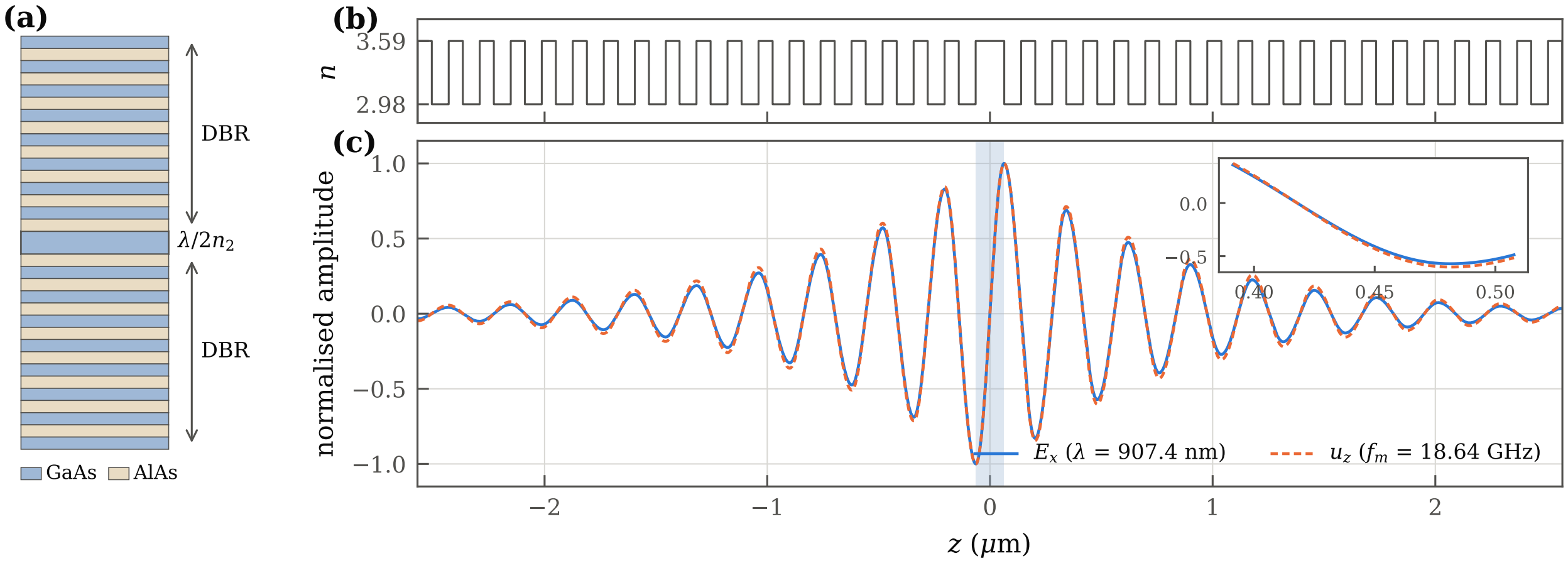


Figure S1: Planar GaAs/AlAs Bragg cavity. (a) Layer sequence. (b) Refractive index. (c) Normalized optical field $E_x$ and acoustic displacement $u_z$ from the transfer matrix; the shaded band is the spacer and the inset magnifies one period.

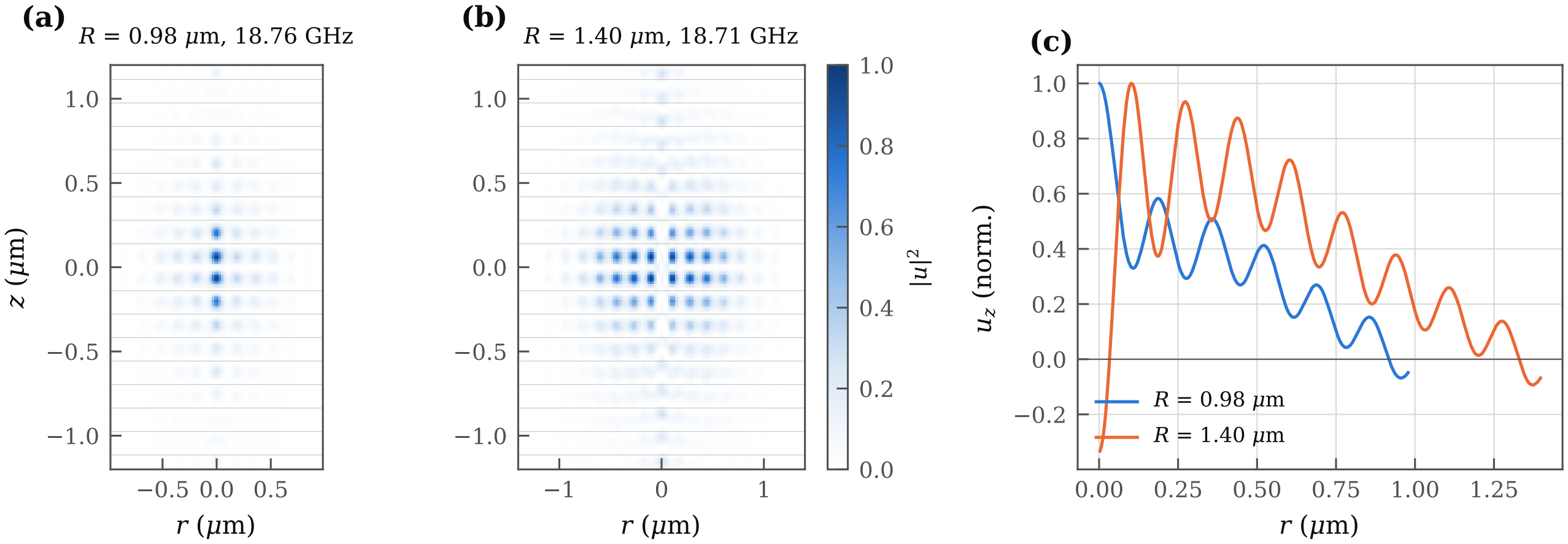


Figure S2: Confined breathing modes of GaAs/AlAs micropillars with 30 periods on each side. (a,b) $|\mathbf{u}|^2$ for $R = 0.98$ and $1.40\,\mu$m. (c) $u_z(r)$ on the spacer/AlAs interface. Isotropic elastic constants; see Section S2.

# S2 Numerical methods

All calculations use axisymmetric finite elements (COMSOL Multiphysics) with the azimuthal order $m$ as a parameter. The air region extends $1.5\,\mu$m beyond the sidewall and $1.0\,\mu$m beyond the stack and is surrounded by a 0.6-$\mu$m perfectly matched layer built from five separate domains (side, top, bottom and two corners), each with its correct stretching direction. Enlarging the air region to 2.3 and $1.7\,\mu$m changes the quality factors by less than 0.1%. The Bragg mode is selected at each radius as the $\sigma_z$-odd mode within 6% above the planar resonance with

Table S1: Coupling factors, zero-point fluctuation and vacuum coupling rate of GaAs/AlAs micropillars with 30 periods on each side (GaAs 63.2 nm, AlAs 76.1 nm, spacer 126.4 nm), computed in an axisymmetric model with $p_{11} = -0.358$, $p_{12} = -0.427$ and $p_{44} = -0.072$ for GaAs and the photoelastic response of AlAs neglected.

| | Symmetric | | | Antisymmetric | | |
|---|---|---|---|---|---|---|
| $R$ ($\mu$m) | 0.98 | 1.14 | 1.32 | 1.06 | 1.22 | 1.40 |
| $g_{\mathrm{om}}^{\mathrm{geo}}$ ($10^{12}\,\mathrm{rad\,s^{-1}/nm}$) | 0.29 | 0.189 | 0.31 | 0.52 | 0.517 | 0.577 |
| $g_{\mathrm{om}}^{\mathrm{pe}}$ ($10^{12}\,\mathrm{rad\,s^{-1}/nm}$) | 1.90 | 2.11 | 2.18 | 3.24 | 3.02 | 3.35 |
| $x_{\mathrm{zpf}}$ ($10^{-7}\,\mathrm{nm}$) | 10.7 | 8.21 | 7.45 | 6.02 | 5.49 | 4.42 |
| $g_0$ ($10^{6}\,\mathrm{rad\,s^{-1}}$) | 2.30 | 1.88 | 1.85 | 2.26 | 1.94 | 1.74 |
| $g_0/2\pi$ (MHz) | 0.37 | 0.30 | 0.29 | 0.36 | 0.31 | 0.28 |

the largest spacer energy fraction and followed continuously through the anticrossings. The mechanical problem is solved for the free spacer disk, and the breathing mode is taken as the mode with the largest vacuum coupling within a factor of two of 17.8 GHz, since the largest ratio $\int u_z^2 / \int u_r^2$ alone can select modes that are even in $z$ and do not couple to $|\mathbf{E}|^2$ by symmetry. The coupling per unit displacement follows from the moving-boundary integral over the disk surface and from the photoelastic overlap with $p_{11} = -0.29$, $p_{12} = -0.27$ and $p_{44} = -0.072$, normalized to the maximum displacement, and $g_0 = G\,x_{\mathrm{zpf}}$ with $x_{\mathrm{zpf}} = u_{\mathrm{max}}[\hbar/(2\Omega_m \int \rho|\mathbf{u}|^2 \mathrm{d}V)]^{1/2}$; at $R = 1\,\mu$m this gives $G_{\mathrm{geo}}/2\pi = -0.863$ THz/nm, $G_{\mathrm{pe}}/2\pi = -1.16$ THz/nm, $x_{\mathrm{zpf}} = 2.18$ fm and $g_0/2\pi = 4.42$ MHz for the breathing mode at 17.816 GHz. The cubic photoelastic tensor is used with its components along the cylindrical axes, which neglects the azimuthal dependence introduced by the anisotropy $p_{11} - p_{12} - 2p_{44} \approx 0.12$.

The outgoing amplitudes are sampled 0.6 $\mu$m outside the sidewall ($E_z$ on the mid-plane for the TM channel) and divided by $E_r$ at $(R/3, t_c/4)$ inside the cavity, which removes the arbitrary amplitude and phase of each computed eigenvector and makes the amplitudes comparable between radii. Power balances use $\mathbf{S} = \frac{1}{2}\mathrm{Re}(\mathbf{E} \times \mathbf{H}^*)$ on closed boxes around the pillar, with $\mathbf{H}$ obtained from $\nabla \times \mathbf{E}$, and the quality factor recomputed from the flux, $\omega W/P$ with $W$ the stored energy and $P$ the total outgoing power, agrees with the eigenvalue $Q$ to within 1.5% at all radii, which confirms that the boxes capture all losses.

# S3 Closed-form $Q(R)$ and the Friedrich–Wintgen condition

Inside the disk a field regular on the axis is $J_1(\beta r) = \frac{1}{2}[H_1^{(1)}(\beta r) + H_1^{(2)}(\beta r)]$, so an inward wave $b\,H_1^{(2)}$ is accompanied by an outward wave $b\,H_1^{(1)}$ that has acquired the phase $i\,e^{2i\beta R}$ at $r = R$. The sidewall source launches an outgoing field $s_{\mathrm{out}}$ and an inward $\mathrm{TM}_0$ wave $s_{\mathrm{in}}$, which returns to the boundary, where it is transmitted with amplitude $t$ and reflected with amplitude $r$, and summing the round trips gives

$$A_{\mathrm{out}} = s_{\mathrm{out}} + \frac{t\,s_{\mathrm{in}}\,i\,e^{2i\beta R}}{1 - i\,r\,e^{2i\beta R}} = C\big[1 + \xi F(R)\big], \qquad F = \frac{1}{1 - i\,r\,e^{2i\beta R}}, \tag{S3}$$

with the complex ratio $\xi = (ts_{\mathrm{in}}/r)/(s_{\mathrm{out}} - ts_{\mathrm{in}}/r)$. As $R$ varies, $F$ traces the circle with centre $1/(1 - r^2)$ and radius $r/(1 - r^2)$, and $A_{\mathrm{out}}$ vanishes only if $-1/\xi$ lies on this circle. Because $\xi$ itself depends on the radius through the coupling between the sidewall source and the $\mathrm{TM}_0$ wave, Eq. (4) of the main text is combined with the coupled-mode analysis of the next section, in which the radial resonance is computed from the stack and its sidewall alone, to obtain a full quantitative description.

In the coupled-mode description a non-radiating state must be orthogonal to the coupling vector $\mathbf{v} \propto (d_W, -d_B)^{\mathrm{T}}$, with $\gamma_{B,W} = d_{B,W}^2$, and at the same time be an eigenvector of the Hermitian part. These two requirements give $\omega_B d_W - \kappa d_B = \lambda d_W$ and $\kappa d_W - \omega_W d_B = -\lambda d_B$, and eliminating $\lambda$ yields Eq. (6) of the main text. Because time-reversal symmetry allows $d_{B,W}$ and $\kappa$ to be chosen real, this is a single real condition, which the radius alone can satisfy.

# S4 Coupled-mode analysis of the maxima

In the coupled-mode description of the main text, the radial resonance W is computed from the stack and its sidewall alone, and only the parameters $\kappa$, $\gamma_B$ and $\gamma_0$ are fitted to the eigenvalues of the cavity mode. The

resulting eigenvector is then compared with the field of the cavity mode, while the radiated field is analysed in Section S6.

**Facet reflection of the $\mathrm{TM}_0$ supermode.** The partner resonance W is constructed without reference to the cavity mode, and the only quantity without a closed form is the reflection coefficient $r_s$ of the $\mathrm{TM}_0$ supermode at the sidewall, which we compute by mode matching. Since $\beta R \approx 12$–$22$ at the radii of interest, the sidewall is treated locally as a planar facet with $x$ normal to it (the radial direction of the pillar) and $y$ along the stacking direction (the pillar axis), the stack filling $x < 0$ and air $x > 0$. For the TM polarization the field is then $H_z(y)\, e^{\pm i\beta x}$, with $E_y \propto (\beta/\varepsilon) H_z$ the component that becomes $E_z$ in the pillar, and the cylindrical geometry of the pillar enters only through the Hankel functions of the resonance condition below, while the effect of the sidewall curvature on the reflection itself is neglected.

In each half-space the transverse modes solve

$$\varepsilon \frac{1}{s} \frac{d}{dy} \left( \frac{1}{\varepsilon s} \frac{dH}{dy} \right) + k_0^2 \varepsilon H = \beta^2 H, \tag{S4}$$

with $\varepsilon(y)$ the permittivity of the stack for $x < 0$ and $\varepsilon = 1$ for $x > 0$, and $s(y) = 1 + i\sigma(y)$ a complex coordinate stretching that equals 1 in the stack and in $2\,\mu\mathrm{m}$ of air on each side and grows quadratically in $1.2\,\mu\mathrm{m}$ of perfectly matched layer at both ends. Equation (S4) is discretized on a cell-centred finite-volume grid with a step of at most 4 nm and cell faces on every material interface, which builds the continuity of $H_z$ and of $\varepsilon^{-1} \partial_y H_z$ into the scheme with second-order accuracy. On a grid of $n$ cells each half-space has exactly $n$ modes $\{H_m(y), \beta_m\}$ with $\mathrm{Im}\, \beta_m \geq 0$, a set that is complete for the discretized field. On the stack side the $\mathrm{TM}_0$ supermode is selected among the guided supermodes as the even mode with real $1 < \beta/k_0 < n_{\mathrm{GaAs}}$ and the largest spacer energy fraction ($n_{\mathrm{eff}} = 1.73$ at 320 THz), and having $\beta > k_0$ it decays exponentially into the air above and below the stack. On the air side every mode has $\beta^2 = k_0^2 - k_y^2$ and either propagates in $x$ ($k_y < k_0$), carrying the radiation of the W resonance, or is evanescent ($k_y > k_0$) and stores the near field of the facet, while the $\mathrm{TM}_0$ supermode has no counterpart for $x > 0$.

An incident $\mathrm{TM}_0$ supermode of amplitude $a$ excites reflected modes $b_m$ of the stack and transmitted modes $t_m$ of the air side, and the continuity of $H_z$ and $E_y$ at $x = 0$ in every cell gives

$$\sum_m H_m^{\mathrm{L}} (a\, \delta_{m0} + b_m) = \sum_m H_m^{\mathrm{R}} t_m, \qquad \frac{1}{\varepsilon} \sum_m \beta_m^{\mathrm{L}} H_m^{\mathrm{L}} (a\, \delta_{m0} - b_m) = \sum_m \beta_m^{\mathrm{R}} H_m^{\mathrm{R}} t_m, \tag{S5}$$

a square linear system for the $2n$ unknowns $b_m$ and $t_m$ that is solved directly. Because both mode sets are complete on the grid, no truncated basis is involved, and the only approximations are the grid step and the finite PML. Since a reflected wave has $\beta \to -\beta$, $H_z$ and $E_y$ reflect with opposite signs, and we define the reflection coefficient for $E_y$, which becomes $E_z$ in the pillar, as $r_s = -b_0/a$ with the reference plane at the sidewall. This is the convention of the resonance condition below, which requires the outgoing wave $H_1^{(1)}(\beta r)$, reflected at $r = R$, to reproduce the incoming wave $H_1^{(2)}(\beta r)$ of the regular solution $J_1 = (H_1^{(1)} + H_1^{(2)})/2$ inside the disk.

The scheme reproduces the analytic effective index of an isolated spacer slab to $2 \times 10^{-3}$ and, for a 2-$\mu$m-thick GaAs slab, the normal-incidence Fresnel coefficient $(n - 1)/(n + 1) = 0.566$ of $E_y$ to within 0.009, and halving the grid step or enlarging the air region and the PML changes $|r_s|$ by less than 0.002. For the stack we obtain $|r_s| = 0.23$–$0.37$ and $\arg r_s = 0.10$–$0.28\pi$ between 312 and 328 THz, with $r_s = 0.303\, e^{0.107i\pi}$, $0.282\, e^{0.111i\pi}$, $0.262\, e^{0.129i\pi}$ and $0.255\, e^{0.142i\pi}$ at the frequencies of the maxima $l = 4$–$7$. This modulus, much smaller than the Fresnel value of bulk GaAs, reflects the large fraction of the supermode energy in the air layers and in the evanescent tails above and below the stack, which overlap well with the radiating modes of the air side.

**Radial resonance and coupled-mode fit.** The radial resonance follows from $r_s H_1^{(1)}(\beta R)/H_1^{(2)}(\beta R) = 1$ for complex $\beta$, converted to $\omega_W - i\gamma_W/2$ with the group index $n_g \approx 4.9$ of the stack supermode. The eigenvalues of Eq. (5) of the main text, with the non-interfering loss added as $-i\gamma_0/2$ to the Bragg-mode element, are fitted to the FEM branch over $|R - R^*| < 70\,\mathrm{nm}$ with $\omega_B(R)$ linear in $R$, the computed $\omega_W(R)$ and $\gamma_W(R)$ shifted rigidly by $\delta R$, a single common channel ($q = \pm 1$), and $\kappa$, $\gamma_B$ and $\gamma_0$ as free parameters, excluding the points at which the mode tracking jumps to another branch (spacer fraction below 0.69). Table S2 lists the fitted values. The rigid shift, $\delta R = 27\,\mathrm{nm}$ at $l = 4$ and 5 and 9–13 nm at $l = 6$–$8$, we attribute to the curvature of the sidewall, which the planar facet calculation neglects.

Table S2: Coupled-mode parameters of the maxima. $Q_W$ is computed; $\delta R$, $|\kappa|$, $Q_B$ and $Q_0$ are fitted to $f(R)$ and $Q(R)$; $X_W^{\mathrm{CMT}}$ is the $\mathrm{TM}_0$ share of the eigenvector at the maximum and $X_W^{\mathrm{field}}$ the value measured from $E_z(r)$.

| $l$ | $Q_W$ | $\delta R$ (nm) | $\lvert\kappa\rvert/2\pi$ (THz) | $Q_B$ | $Q_0$ | $X_W^{\mathrm{CMT}}$ | $X_W^{\mathrm{field}}$ |
| --- | --- | --- | --- | --- | --- | --- | --- |
| 4 | 28.7 | $-27$ | 1.28 | 303 | $9.8 \times 10^3$ | 8.5% | 7.5% |
| 5 | 34.0 | $-27$ | 0.71 | 650 | $6.4 \times 10^3$ | 4.9% | 4.4% |
| 6 | 38.9 | $-9$ | 0.27 | 1401 | $3.3 \times 10^4$ | 2.6% | 2.5% |
| 7 | 43.7 | $-12$ | 0.23 | 2364 | $4.6 \times 10^4$ | 1.8% | 2.0% |
| 8 | 48.9 | $-13$ | 0.17 | 4418 | $2.9 \times 10^4$ | 1.1% | 1.4% |

**Eigenvector check: two-wave decomposition of $E_z$.** The fit of $E_z(r, 0) = a\,J_1(k_B r) + b\,J_1(k_W r)$ inside the pillar uses variable projection, with $a$ and $b$ obtained by linear least squares for each pair $(k_B, k_W)$ and $k_W$ started at the slab value $n_{\mathrm{eff}}k_0$. At the $l = 4$ maximum it gives $k_B R = 1.72$, $k_W/k_0 = 1.739$ (slab value 1.732), $|b/a| = 3.80$, $\arg(b/a) = -0.99\pi$ and an rms residual of 1.5%, which identifies the fast modulation as the $\mathrm{TM}_0$ wave. The $\mathrm{TM}_0$ admixture is $X_W = |b|^2 u_W/W_{\mathrm{sp}}$, with

$$u_W = n_{\mathrm{G}}^2 \int_{-t_c/2}^{t_c/2} \frac{|E_z|^2 + |E_x|^2}{|E_z(0)|^2}\,\mathrm{d}z \;\times\; 2\pi \int_0^R J_1^2(k_W r)\, r\,\mathrm{d}r, \tag{S6}$$

where the vertical integral uses the analytic $\mathrm{TM}_0$ slab profile and $W_{\mathrm{sp}}$ is the spacer energy of the eigenvector; at a Friedrich–Wintgen point $X_W = \gamma_B/(\gamma_B + \gamma_W)$. At the maxima $l = 4$–$8$ ($R = 1.000$, 1.291, 1.584, 1.858 and 2.147 $\mu$m) we obtain $X_W = 7.5$, 4.4, 2.5, 2.0 and 1.4%, with rms residuals between 1.5 and 1.9%. The admixture thus decreases approximately as $R^{-2.2}$, with $X_W R^2$ between 0.063 and 0.075 $\mu\mathrm{m}^2$, as expected for a sidewall effect diluted by the area of the spacer disk. In all five cases $\arg(b/a)$ lies within $0.02\pi$ of 0 or $\pi$, i.e. the two waves are superposed with real coefficients as at a Friedrich–Wintgen point, and the sign alternates from one maximum to the next because each successive $R_l$ adds one radial node of $J_1(k_W r)$ inside the pillar, not because the coupling changes sign. At $l = 4$–$7$ the fitted $k_W/k_0 = 1.739$, 1.721, 1.712 and 1.706 agree to within 0.15% with the effective index of the $\mathrm{TM}_0$ supermode of the complete stack at the frequency of each maximum (1.7392, 1.7204, 1.7095 and 1.7065 from the exact transfer matrix) and exceed the value of the isolated spacer slab by 0.4–0.65%, which identifies the radial wave as the $\mathrm{TM}_0$ supermode of the whole stack and contributes to the shift of the maxima to radii 4–18 nm below the slab estimate $R_l$.

**The W mode in the finite-element model.** With the shift of the eigenvalue solver placed at $f_W + if_W/(2Q_W)$ from the computed branch, the solver returns the strongly damped radial resonance, identified as the same-parity mode closest to the shift with the largest $E_z$ share of the spacer energy ($p_z \approx 0.25$, against 0.02 and 0.006 for the cavity mode at $l = 4$ and 7). Figure 3(a,b) of the main text ($l = 4$) and Fig. S3 ($l = 7$) compare both FEM branches with the eigenvalues of Eq. (5) of the main text, whose parameters were fitted to the cavity branch only. The real frequencies cross at $R = 0.963$ and 1.841 $\mu$m, where the quality factor of the cavity mode is about $10^3$ and $10^4$, 39 and 25 nm before its maximum. The FEM values $Q_W = 20$–$22$ at $l = 4$ and 36–40 at $l = 7$ lie 25% and 13% below the planar-facet estimate, a difference that decreases with $R$ and that we attribute to the curvature of the sidewall and to the partial conversion of the $\mathrm{TM}_0$ wave into other polarizations at the sidewall, neither of which is contained in the planar calculation of $r_s$. The fields at the maximum (insets) show the contrast between the two modes: the cavity mode is confined to the spacer and the first mirror periods and is dark in the mid-plane direction, whereas the W mode, with a spacer fraction of only 0.39 at $l = 4$ and 0.51 at $l = 7$, fills the spacer with the radial standing wave and radiates strongly through the sidewall.

# S5 Field patterns of the higher-order maxima

Figure S4 shows the modes at the maxima $l = 5$–$7$, whose radial profiles carry a number of weak oscillations that grows with $l$.

# S6 Decomposition of the radiated power

**Projection of the outgoing field onto the $\mathrm{TM}_0$ channel.** The complex field on a closed surface around the pillar carries the phase structure of each radiation channel and therefore allows the $\mathrm{TM}_0$ part to be separated

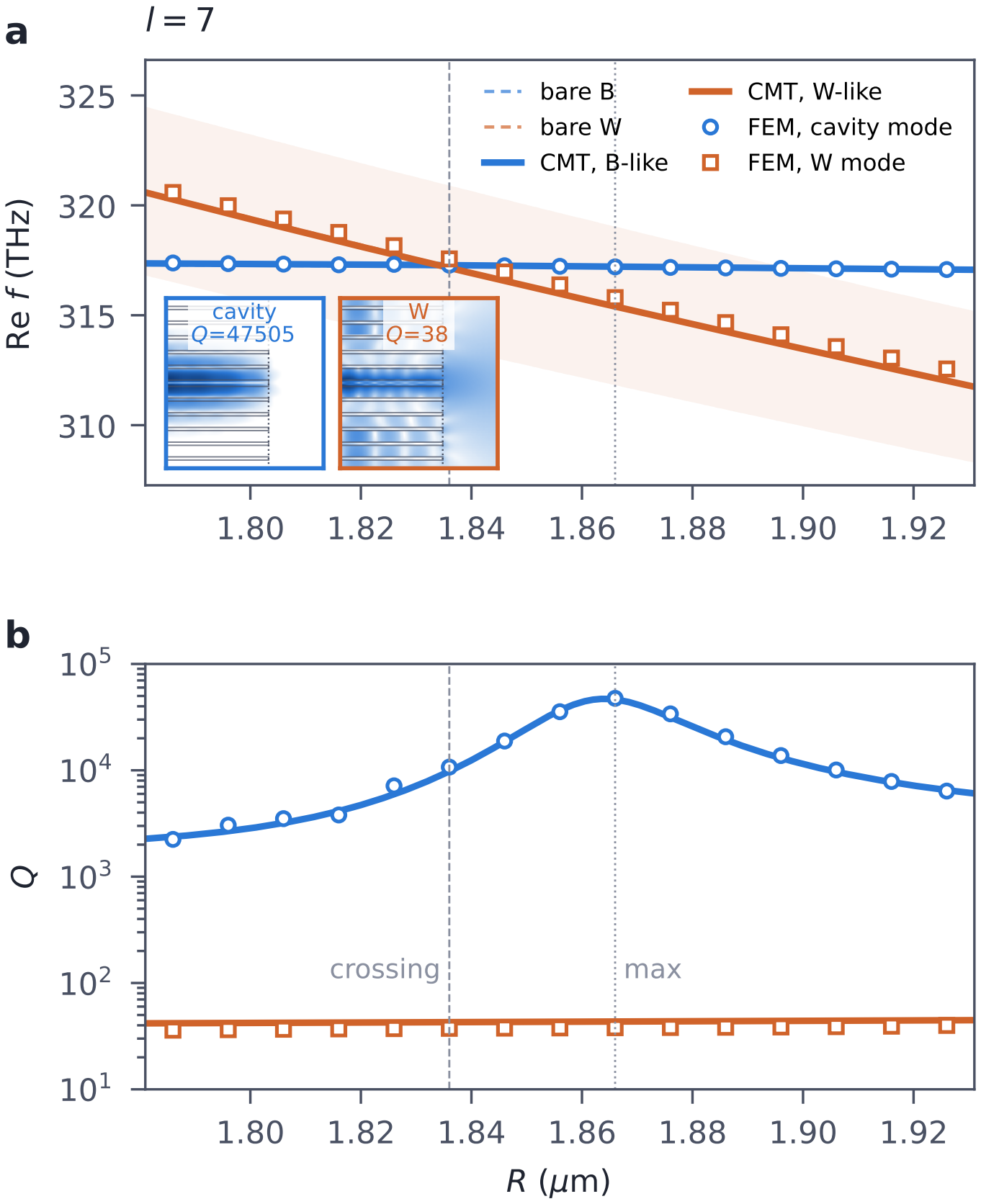


Figure S3: The two coupled modes through the $l = 7$ maximum, as in Fig. 3(a,b) of the main text: (a) real frequency and (b) quality factor of the cavity mode (circles) and of the W mode (squares) from FEM, with the eigenvalues of the coupled-mode model (solid) and the bare branches (dashed); insets: $\log_{10}|\mathbf{E}|^2$ of both modes at the maximum.

without assumptions on the angular patterns. We store the tangential fields $(\mathbf{E}, \mathbf{H})$ on a cylinder and two caps at a fixed distance from the sidewall for every radius of the scan and project the field $V$ at a given radius onto a template $T$ with $a = \langle T, V\rangle/\langle T, T\rangle$, where $\langle A, B\rangle = \oint(\mathbf{E}_A^* \cdot \mathbf{E}_B + Z_0^2\, \mathbf{H}_A^* \cdot \mathbf{H}_B)\, \mathrm{d}A$. The $\mathrm{TM}_0$ share of the radiated power is then $w = |a|^2 P[T]/P[V]$, with $P$ the outward Poynting flux, and $Q_{\mathrm{TM}_0} = Q/w$, $Q_0 = Q/(1 - w)$. As template we take the outgoing field of the W mode at the same radius and on the same surface, computed as in Section S4, which radiates almost exclusively into the $\mathrm{TM}_0$ channel because $Q_W \approx 20$–$50$ while the other channels correspond to $Q_0 \sim 10^4$. The fields of the cavity mode at the two ends of the scan are not suitable as templates, since they also contain the oblique emission of the mirror disks: projecting one end onto the other gives $w = 0.52$ at $l = 4$ and 0.29 at $l = 7$ instead of 1, and the resulting $\mathrm{TM}_0$ shares at the maxima range from 3 to 16% depending on the choice of the ends.

With the W template the $\mathrm{TM}_0$ channel carries 3.0% of the loss at the $l = 4$ maximum and 2.5% at $l = 7$, i.e. $Q_{\mathrm{TM}_0} = 3.4 \times 10^5$ and $1.9 \times 10^6$, and the remaining loss, $Q_0 = 1.06 \times 10^4$ and $4.9 \times 10^4$, agrees to within 8% with $\gamma_0$ of the coupled-mode fit ($9.8 \times 10^3$ and $4.6 \times 10^4$, Table S2). This is an independent check, since the fit uses only the complex eigenfrequencies and the projection only the outgoing field [Fig. 4(a,b) of the main text]. Relative to the radiation far from the maximum, $Q \approx 980$ at $l = 4$ and $8 \times 10^3$ at $l = 7$, the $\mathrm{TM}_0$ loss is suppressed by factors of about 350 and 230, so the interference does not weaken with the radius, and the total $Q$ rises only by factors of 10 and 6 because the maximum is set almost entirely by the oblique channel. $Q_{\mathrm{TM}_0}$ diverges approximately as $|R - R_0|^{-2}$ around a radius $R_0$ that lies 2.8 nm outside the maximum of $Q$ [Fig. 4(c) of the main text], and its largest values, $2.3 \times 10^6$ at $l = 4$ and $1.6 \times 10^8$ at $l = 7$ one grid point (1 nm) from $R_0$, depend only on how closely the discrete radii approach the zero.

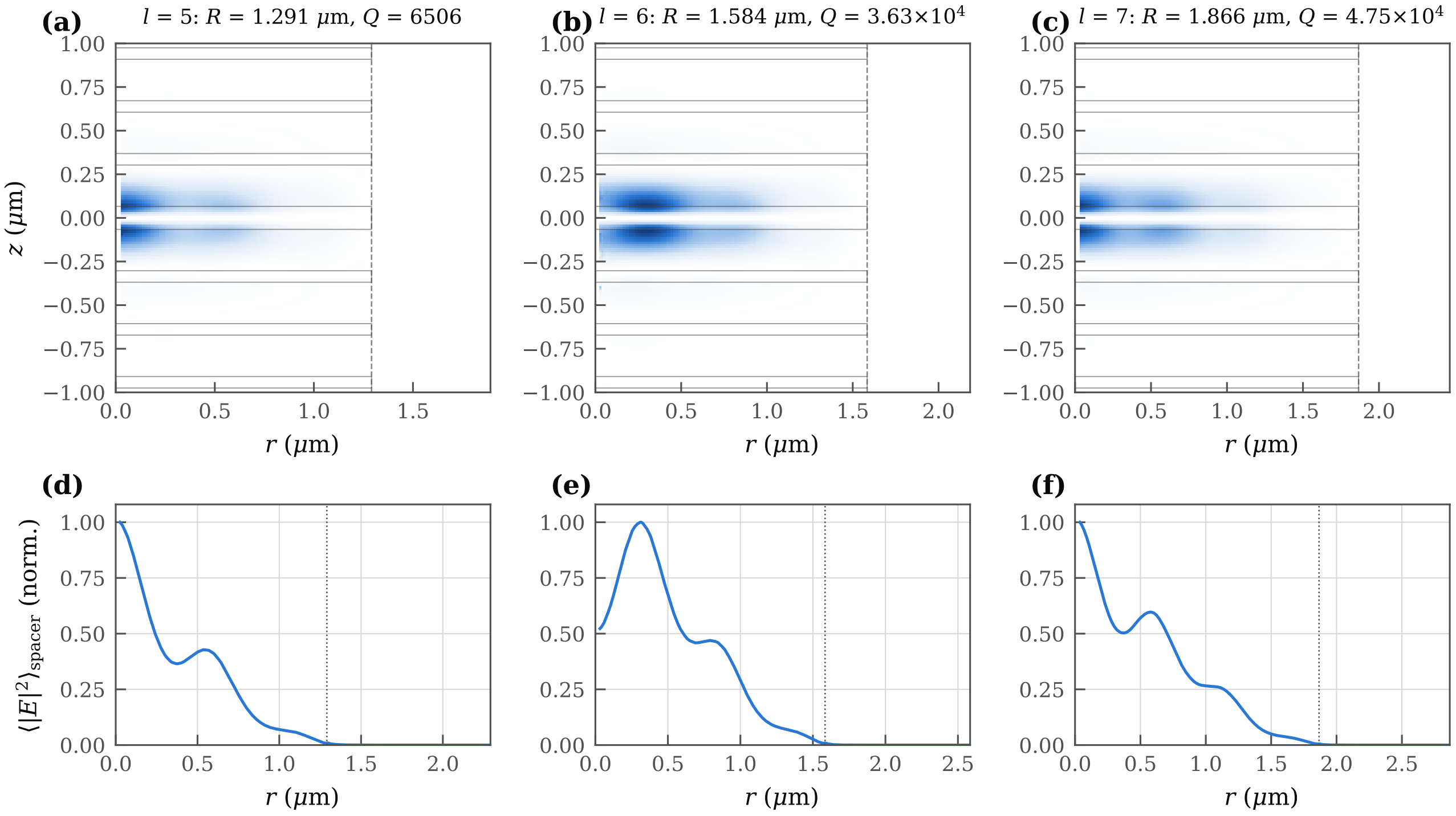


Figure S4: (a–c) $|\mathbf{E}|^2$ at the maxima $l = 5$, 6 and 7. (d–f) $|\mathbf{E}|^2$ averaged over the spacer thickness versus $r$; dotted lines mark the sidewall.

**Two-template decomposition and the radius dependence of the oblique loss.** Close to the crossing the W template accounts for 98% ($l = 4$) and 87% ($l = 7$) of the radiated power, but 50 nm beyond the maximum only for 63% and 39%. To identify the remainder we decompose the outgoing field by least squares onto the W field and an oblique template, taken as the cavity field at the maximum after removal of its 3% W component. The radiation that resembles neither template stays below 6% at $l = 4$ and 5% at $l = 7$, except at the far end of the $l = 7$ scan (23%), and the cross terms are below 3%, so the remainder has the pattern of the oblique channel. The partial quality factor of this channel, $Q_{\mathrm{obl}}$, falls monotonically through each maximum, from $1.55 \times 10^4$ to $1.06 \times 10^4$ and $7.8 \times 10^3$ at $R^* - 15$, $R^*$ and $R^* + 15$ nm for $l = 4$ and from $5.3 \times 10^4$ to $4.9 \times 10^4$ and $3.8 \times 10^4$ at $R^* - 5$, $R^*$ and $R^* + 15$ nm for $l = 7$ [dashed lines in Fig. 4(a,b) of the main text]. Within each maximum the oblique loss therefore increases with the radius, opposite to the overall growth of $Q_0$ from one maximum to the next, which we attribute to a slow oscillation of the scattering at the mirror disks with the radius. Because the $\mathrm{TM}_0$ loss vanishes quadratically at $R_0$ while the oblique loss still grows with $R$ there, the total loss is smallest at a slightly smaller radius, and the maximum of $Q$ lies 2.8 nm below the zero of the $\mathrm{TM}_0$ amplitude at both $l = 4$ and $l = 7$. For the same reason the constant $\gamma_0$ of the coupled-mode fit describes the oblique loss only close to the maximum.

**Angular distribution of the radiated power.** The angular distribution of the power through a closed surface just inside the PML provides a simpler but less selective check. The $\mathrm{TM}_0$ wave leaves through the 132-nm-high spacer edge and radiates like the ring of vertical dipoles formed by the sidewall charge $\sigma_b$, with a $\sin^2\theta$ pattern that puts 26, 38 and 49% of the power within $\pm 10$, 15 and $20^\circ$ of the mid-plane. Away from the maxima the measured fractions are 28, 39 and 47%, whereas at the $l = 4$ maximum they drop to 5, 10 and 19%, and the partial quality factor of the mid-plane emission follows $(R - R^*)^{-2}$ with exponents of 1.88 ($l = 4$) and 1.99 ($l = 7$). At the higher maxima almost all power leaves obliquely from the edges of the first mirror disks (Fig. S5). Because the oblique emission also reaches the mid-plane with a nearly proportional pattern within $20^\circ$ of it, the angular distribution cannot separate the channels: attributing the mid-plane emission to $\mathrm{TM}_0$ gives $Q_{\mathrm{TM}_0} = 2.7\text{–}5.1 \times 10^4$ and $Q_0 = 1.3\text{–}1.7 \times 10^4$ at $l = 4$, which overestimates the $\mathrm{TM}_0$ loss by about an order of magnitude compared with the projection.

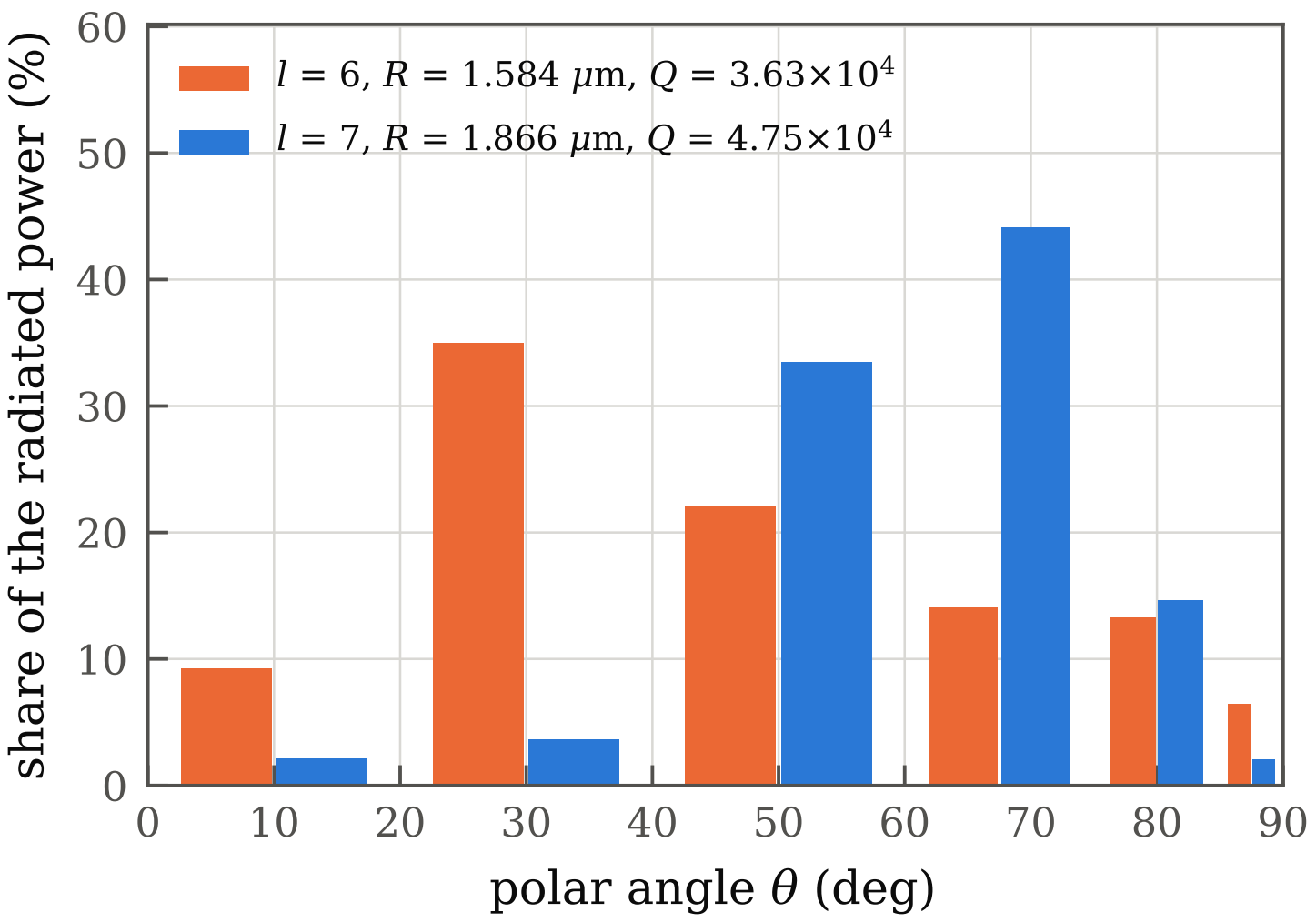


Figure S5: Fraction of the radiated power per polar-angle interval ($0^\circ$: pillar axis, $90^\circ$: mid-plane) at the $l = 6$ and $l = 7$ maxima, from the Poynting flux through a closed surface just inside the PML. At $l = 7$ only 2% of the power leaves within $5^\circ$ of the mid-plane and 92% between $40^\circ$ and $85^\circ$, i.e. from the edges of the first mirror disks.

**Near field and Poynting flow.** Figure S6 shows $\log_{10}|\mathbf{E}|^2$ and the Poynting flow at $R = 0.92$, 1.00 and 1.10 $\mu$m, below, at and above the $l = 4$ maximum and at the same radii as Fig. 2(c) of the main text, together with the lateral power flux through a cylinder 0.8 $\mu$m outside the sidewall [Fig. S6(d)]. The near-field intensity is dominated by the localized cavity field and differs little between the three radii, because the cancelled $\mathrm{TM}_0$ wave carries only a small fraction of the field energy. The difference lies in the flow outside the pillar. Away from the maximum the power leaves the sidewall along the mid-plane [Fig. S6(a,c)], whereas at the maximum it originates from the edges of the first mirror disks [Fig. S6(b)]. Accordingly, the power leaving through the spacer band, $|z| < 0.12\,\mu$m, drops to 1.0% of the total loss at the maximum, against 13.7 and 12.1% at the other two radii [Fig. S6(d)]. The small closed loops of the flow at the edges of the first mirror disks appear on both sides of the maximum and do not depend on the size of the computational domain, so they are not a signature of the quasi-BIC, and no flow singularity specific to the quasi-BIC is found outside the pillar.

# S7 Spacer thickness as a second parameter

Keeping the mirrors at their quarter-wave design and varying the spacer thickness from 105 to 158 nm moves the planar resonance across the wide GaAs/air stop band with planar quality factors between $5 \times 10^5$ and $1.5 \times 10^6$. Around the $l = 4$ maximum we computed $c_{\mathrm{TM}}$ on a grid of $t_c = 129.64$–$134.64$ nm (step 1 nm) and $R - R^*(t_c) = \pm 40$ nm (step 4 nm). The maximum of $Q$ increases with the spacer thickness by about 15% per nanometre, from $1.03 \times 10^4$ at $t_c = 131.64$ nm to $1.19 \times 10^4$, $1.39 \times 10^4$ and at least $1.65 \times 10^4$ at $t_c = 132.64$, 133.64 and 134.64 nm, while the frequency decreases by 1.7 THz per nanometre; since the $\mathrm{TM}_0$ channel is closed at the maximum, this gain reflects a decrease of the oblique loss and offers a second design parameter besides the taper of the main text. Every row of the grid, however, passes the origin of the complex $c_{\mathrm{TM}}$ plane at almost the same distance, $(5.2\text{–}6.1) \times 10^{-4}$ relative to $|c_{\mathrm{TM}}| \approx 0.04$ far from the maximum. A local linear fit shows that the derivatives of $c_{\mathrm{TM}}$ with respect to $R$ and $t_c$ are antiparallel to within $0.01\pi$, because both parameters change essentially only the detuning $\omega_B - \omega_W$ of Eq. (6) of the main text, so the $(R, t_c)$ plane is degenerate to first order and cannot isolate a zero of the $\mathrm{TM}_0$ amplitude. Since the non-interfering loss makes the eigenvector complex, such a zero requires a second parameter that acts on the oblique channel or on the coupling phase rather than on the detuning, and even there the total $Q$ would remain bounded by the oblique loss, $Q \leq Q_0 \approx 1.06 \times 10^4$ at $l = 4$, only about 3% above the value reached at $t_c = 131.64$ nm. Reducing the air gap instead, while keeping each period a half wavelength, makes the mirrors non-quarter-wave, shifts the planar resonance by up to 9% and lowers the planar quality factor to $1.5 \times 10^3$ at a 90-nm gap, so this is not a useful direction.

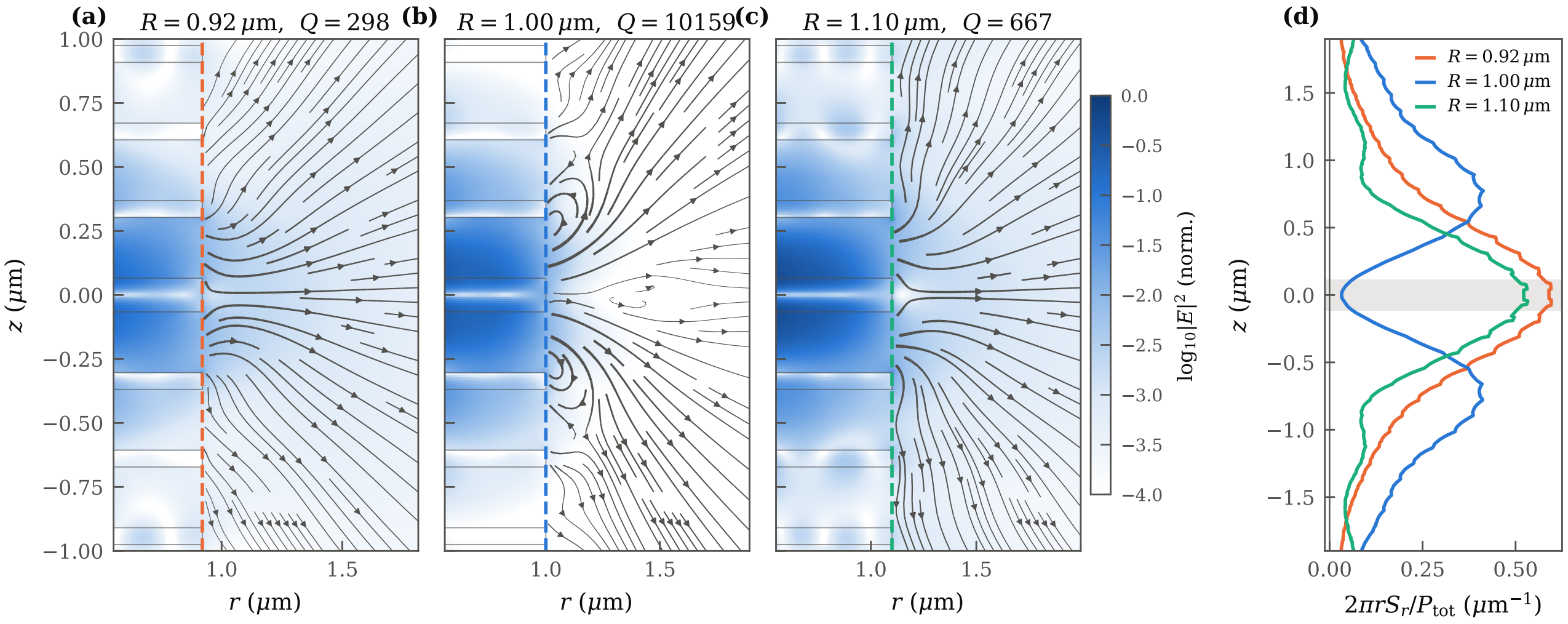


Figure S6: $\log_{10}|\mathbf{E}|^2$ (four decades) with Poynting-flow streamlines, whose width scales with $\sqrt{|\mathbf{S}|}$, outside the pillar at $R = 0.92$ (a, $Q = 298$), 1.00 (b, the $l = 4$ maximum, $Q = 1.02 \times 10^4$) and $1.10\,\mu$m (c, $Q = 667$); dashed lines mark the sidewall and thin lines the GaAs disks. (d) Lateral power flux $2\pi r S_r(z)$ through a cylinder $0.8\,\mu$m outside the sidewall, normalized to the total loss, for the same three radii; the shaded band is the spacer.

# S8 Optical and optomechanical figures of merit at the maxima

Table S3 collects the quality factor, the optical linewidth, the breathing frequency, the sideband resolution and the vacuum coupling at the five maxima of the untapered pillar discussed in Section 6 of the main text.

Table S3: Optical and optomechanical figures of merit at the maxima $l = 4$–$8$: radius $R^*$ and quality factor of the maximum, optical linewidth $\kappa/2\pi = f/Q$, frequency $f_m$ of the spacer breathing mode, sideband resolution $\Omega_m/\kappa$, vacuum coupling $g_0/2\pi$ (moving boundary and photoelasticity) and $g_0/\kappa$.

| $l$ | $R^*$ ($\mu$m) | $Q$ | $\kappa/2\pi$ (GHz) | $f_m$ (GHz) | $\Omega_m/\kappa$ | $g_0/2\pi$ (MHz) | $g_0/\kappa$ |
| --- | --- | --- | --- | --- | --- | --- | --- |
| 4 | 1.002 | $1.03 \times 10^4$ | 31.3 | 17.81 | 0.57 | 4.38 | $1.4 \times 10^{-4}$ |
| 5 | 1.291 | $6.51 \times 10^3$ | 49.0 | 17.86 | 0.36 | 3.58 | $7.3 \times 10^{-5}$ |
| 6 | 1.584 | $3.63 \times 10^4$ | 8.76 | 17.89 | 2.04 | 3.01 | $3.4 \times 10^{-4}$ |
| 7 | 1.866 | $4.75 \times 10^4$ | 6.68 | 17.93 | 2.68 | 2.51 | $3.8 \times 10^{-4}$ |
| 8 | 2.147 | $3.09 \times 10^4$ | 10.3 | 17.94 | 1.75 | 2.21 | $2.2 \times 10^{-4}$ |

# References


[1] S. G. Johnson *et al.*, “Perturbation theory for Maxwell’s equations with shifting material boundaries,” Phys. Rev. E **65**, 066611 (2002).

[2] S. Adachi and K. Oe, “Internal strain and photoelastic effects in $Ga_{1-x}Al_xAs/GaAs$ and $In_{1-x}Ga_xAs_yP_{1-y}/InP$ crystals,” J. Appl. Phys. **54**, 6620–6627 (1983).

[3] F. R. Lamberti *et al.*, “Optomechanical properties of GaAs/AlAs micropillar resonators operating in the 18 GHz range,” Opt. Express **25**, 24437–24447 (2017).



\begin{thebibliography}{99}
		\bibitem{Aspelmeyer2014} M. Aspelmeyer, T. J. Kippenberg, and F. Marquardt, ``Cavity optomechanics,'' Rev. Mod. Phys. \textbf{86}, 1391--1452 (2014).
		\bibitem{Chan2011} J. Chan \textit{et al.}, ``Laser cooling of a nanomechanical oscillator into its quantum ground state,'' Nature \textbf{478}, 89--92 (2011).
		\bibitem{Riedinger2016} R. Riedinger \textit{et al.}, ``Non-classical correlations between single photons and phonons from a mechanical oscillator,'' Nature \textbf{530}, 313--316 (2016).
		\bibitem{Fainstein2013} A. Fainstein, N. D. Lanzillotti-Kimura, B. Jusserand, and B. Perrin, ``Strong optical-mechanical coupling in a vertical GaAs/AlAs microcavity for subterahertz phonons and near-infrared light,'' Phys. Rev. Lett. \textbf{110}, 037403 (2013).
		\bibitem{Anguiano2017} S. Anguiano \textit{et al.}, ``Micropillar resonators for optomechanics in the extremely high 19--95-GHz frequency range,'' Phys. Rev. Lett. \textbf{118}, 263901 (2017).
		\bibitem{Lamberti2017} F. R. Lamberti \textit{et al.}, ``Optomechanical properties of GaAs/AlAs micropillar resonators operating in the 18 GHz range,'' Opt. Express \textbf{25}, 24437--24447 (2017).
		\bibitem{Lalanne2004} P. Lalanne, J. P. Hugonin, and J. M. G\'erard, ``Electromagnetic study of the quality factor of pillar microcavities in the small diameter limit,'' Appl. Phys. Lett. \textbf{84}, 4726--4728 (2004).
		\bibitem{Reitzenstein2009} S. Reitzenstein \textit{et al.}, ``Oscillatory variations in the Q factors of high quality micropillar cavities,'' Appl. Phys. Lett. \textbf{94}, 061108 (2009).
		\bibitem{Gregersen2010} N. Gregersen \textit{et al.}, ``Numerical and experimental study of the Q factor of high-Q micropillar cavities,'' IEEE J. Quantum Electron. \textbf{46}, 1470--1483 (2010).
		\bibitem{Rybin2017} M. V. Rybin \textit{et al.}, ``High-Q supercavity modes in subwavelength dielectric resonators,'' Phys. Rev. Lett. \textbf{119}, 243901 (2017).
		\bibitem{Hsu2016} C. W. Hsu, B. Zhen, A. D. Stone, J. D. Joannopoulos, and M. Solja\v{c}i\'c, ``Bound states in the continuum,'' Nat. Rev. Mater. \textbf{1}, 16048 (2016).
		\bibitem{Koshelev2018} K. Koshelev, S. Lepeshov, M. Liu, A. Bogdanov, and Y. Kivshar, ``Asymmetric metasurfaces with high-Q resonances governed by bound states in the continuum,'' Phys. Rev. Lett. \textbf{121}, 193903 (2018).
		\bibitem{Kolodny2019} S. Kolodny and I. Iorsh, ``Q/V enhancement of Si micropillar resonator with Bragg reflectors in BIC regime,'' arXiv:1906.09849 (2019).
		\bibitem{Solodovchenko2021} N. Solodovchenko, K. Samusev, D. Bochek, and M. Limonov, ``Bound states in the continuum in strong-coupling and weak-coupling regimes under the cylinder--ring transition,'' Nanophotonics \textbf{10}, 4347--4355 (2021).
		\bibitem{Fitzgerald2021} J. M. Fitzgerald, S. K. Manjeshwar, W. Wieczorek, and P. Tassin, ``Cavity optomechanics with photonic bound states in the continuum,'' Phys. Rev. Res. \textbf{3}, 013131 (2021).
		\bibitem{Peralle2024} C. P\'eralle, S. K. Manjeshwar, A. Ciers, W. Wieczorek, and P. Tassin, ``Quasibound states in the continuum in photonic-crystal-based optomechanical microcavities,'' Phys. Rev. B \textbf{109}, 035407 (2024).
		\bibitem{Manjeshwar2023} S. K. Manjeshwar, A. Ciers, J. Monsel, H. Pfeifer, C. P\'eralle, S. M. Wang, P. Tassin, and W. Wieczorek, ``Integrated microcavity optomechanics with a suspended photonic crystal mirror above a distributed Bragg reflector,'' Opt. Express \textbf{31}, 30212--30226 (2023).
		\bibitem{Chen2016} Y. Chen, Z. Shen, X. Xiong, C.-H. Dong, C.-L. Zou, and G.-C. Guo, ``Mechanical bound state in the continuum for optomechanical microresonators,'' New J. Phys. \textbf{18}, 063031 (2016).
		\bibitem{Zhao2019} M. Zhao and K. Fang, ``Mechanical bound states in the continuum for macroscopic optomechanics,'' arXiv:1902.00614 (2019).
		\bibitem{Tong2020} H. Tong, S. Liu, M. Zhao, and K. Fang, ``Observation of phonon trapping in the continuum with topological charges,'' Nat. Commun. \textbf{11}, 5216 (2020).
		\bibitem{Liu2022} S. Liu, H. Tong, and K. Fang, ``Optomechanical crystal with bound states in the continuum,'' Nat. Commun. \textbf{13}, 3187 (2022).
		\bibitem{Yu2022} Y. Yu, X. Xi, and X. Sun, ``Observation of mechanical bound states in the continuum in an optomechanical microresonator,'' Light Sci. Appl. \textbf{11}, 328 (2022).
		\bibitem{Tong2024} H. Tong, S. Liu, and K. Fang, ``Merging mechanical bound states in the continuum in high-aspect-ratio phononic crystal gratings,'' Commun. Phys. \textbf{7} (2024), doi:10.1038/s42005-024-01692-9.
		\bibitem{Yu2020} Z. Yu and X. Sun, ``Acousto-optic modulation of photonic bound state in the continuum,'' Light Sci. Appl. \textbf{9}, 1 (2020).
		\bibitem{Mercade2020} L. Mercad\'e, \'A. Barreda, and A. Mart\'inez, ``Dispersive optomechanics of supercavity modes in high-index disks,'' Opt. Lett. \textbf{45}, 5238--5241 (2020).
		\bibitem{Yang2021} S. Yang, L. Wan, F. Wang, A. A. Potapov, and T. Feng, ``Strong optomechanical coupling in chain-like waveguides of silicon nanoparticles with quasi-bound states in the continuum,'' Opt. Lett. \textbf{46}, 4466--4469 (2021).
		\bibitem{Johnson2002} S. G. Johnson \textit{et al.}, ``Perturbation theory for Maxwell's equations with shifting material boundaries,'' Phys. Rev. E \textbf{65}, 066611 (2002).
		\bibitem{Adachi1983} S. Adachi and K. Oe, ``Internal strain and photoelastic effects in Ga$_{1-x}$Al$_x$As/GaAs and In$_{1-x}$Ga$_x$As$_y$P$_{1-y}$/InP crystals,'' J. Appl. Phys. \textbf{54}, 6620--6627 (1983).
		\bibitem{Baker2014} C. Baker \textit{et al.}, ``Photoelastic coupling in gallium arsenide optomechanical disk resonators,'' Opt. Express \textbf{22}, 14072--14086 (2014).
		\bibitem{SnyderLove1983} A. W. Snyder and J. D. Love, \textit{Optical Waveguide Theory} (Chapman and Hall, 1983).
		\bibitem{Fan2003} S. Fan, W. Suh, and J. D. Joannopoulos, ``Temporal coupled-mode theory for the Fano resonance in optical resonators,'' J. Opt. Soc. Am. A \textbf{20}, 569--572 (2003).
		\bibitem{Friedrich1985} H. Friedrich and D. Wintgen, ``Interfering resonances and bound states in the continuum,'' Phys. Rev. A \textbf{32}, 3231--3242 (1985).
		\bibitem{Limonov2017} M. F. Limonov, M. V. Rybin, A. N. Poddubny, and Y. S. Kivshar, ``Fano resonances in photonics,'' Nat. Photonics \textbf{11}, 543--554 (2017).
		\bibitem{Bogdanov2019} A. A. Bogdanov, K. L. Koshelev, P. V. Kapitanova, M. V. Rybin, S. A. Gladyshev, Z. F. Sadrieva, K. B. Samusev, Y. S. Kivshar, and M. F. Limonov, ``Bound states in the continuum and Fano resonances in the strong mode coupling regime,'' Adv. Photonics \textbf{1}, 016001 (2019).
		\bibitem{Balram2014} K. C. Balram, M. Davan\c{c}o, J. Y. Lim, J. D. Song, and K. Srinivasan, ``Moving boundary and photoelastic coupling in GaAs optomechanical resonators,'' Optica \textbf{1}, 414--420 (2014).
		\bibitem{SafaviNaeini2014} A. H. Safavi-Naeini \textit{et al.}, ``Two-dimensional phononic-photonic band gap optomechanical crystal cavity,'' Phys. Rev. Lett. \textbf{112}, 153603 (2014).
	\end{thebibliography}
\end{document}